# Expanding the Expressive Power of Optical Computing For Universal Function Approximation Through Phase-keyed Temporal Processing

Nicholas Ganino[1,2,3,§], Parnian Ghapandar Kashani[1,§], Ary Portes[1,2,3], Shiqi Chen[1,2,3], Aydogan Ozcan[1,2,3,*]

[1]Electrical and Computer Engineering Department, University of California, Los Angeles, CA, 90095, USA [2]Bioengineering Department, University of California, Los Angeles, CA, 90095, USA [3]California NanoSystems Institute (CNSI), University of California, Los Angeles, CA, 90095, USA

[§] Equal contribution

*ozcan@ucla.edu

## Abstract

Diffractive optical processors can approximate nonlinear functions without nonlinear optical materials, but their expressive power is constrained by available computational degrees of freedom. Here, we introduce phase-keyed temporal processing to expand the expressive power of optical processors for universal function approximation. Nonlinear input–output mappings arise from phase encoding at the input, while light propagation remains linear. Input-independent phase keys enable distinct spatially varying point-spread function (PSF) sets, with each PSF set assigned to a time slot, while varying the encoded Fourier harmonics expands the computational frequency support of the optical processor. Integrating output intensities across time slots yields richer nonlinear function representations. We experimentally implement 4,096 distinct nonlinear functions in parallel, with additional time slots reducing the function approximation error. Extending the framework to hybrid optical–neural video processing, we achieve 97.65% deepfake detection accuracy across 15 parallel video channels blindly tested with 21,000 video classifications using seven time slots. These results establish temporal phase-keying as a design route to enhancing nonlinear computation with optical processors, while trading spatial encoding requirements for temporal latency.

## Introduction

The growing volume of data in modern computing has driven a need for fast, energy-efficient computational architectures. Optical computing offers a promising way to meet this demand by exploiting high parallelism and low latency inherent in light propagation[1,2]. Through the engineering and optimization of optical features, optical computing systems have performed a wide range of tasks across machine learning, image processing, and holography[3–6].

In order to accomplish computationally demanding tasks, many optical computing systems rely on spectral or temporal processing as a way to boost degrees of freedom[7–9]. Spectral and temporal processing in optical computing systems builds on a rich history of similar kinds of processing conducted in a much broader range of optics-related fields[10–12]. In general, spectral or temporal processing can be used to enhance an optical system’s capabilities in two ways. The first way is using the degrees of freedom afforded by additional spectral or temporal processing channels to increase the number of representations a system can produce. These representations can correspond to the number of channels of an imaging or display system, the number of inputs processed, the throughput of an optical communications channel, etc. A second way is to use these degrees of freedom to boost the representation capacity of an optical system, meaning a single output of the system is richer than what can be produced from a single wavelength or snapshot in time. Crossing the two uses with the two domains gives four categories. **Figure 1** provides a broad overview of optical systems across imaging, optical computing, optical displays, telecommunications and function approximation that fall under each of these categories. For example, an optical method that provides a clear distinction between additional temporal and spectral degrees of freedom is optical coherence tomography (OCT). Both spectral- and time-domain variants of OCT exist to recover depth structures of specimens that single-wavelength or snapshot measurements cannot[13–16]. Diffractive optical processors and integrated photonic systems have similarly been adapted to cover several of these categories. In particular, diffractive processors, which rely on free space wave propagation through successive, optimized diffractive layers to accomplish a computational task, benefit strongly from adopting additional spectral or temporal degrees of freedom. The extension of a baseline diffractive processor to incorporate multiple wavelengths or operate over several time steps has been explored for applications such as image classification, information storage, compressive imaging, and others[17–20]. Most multi-wavelength or multi-timestep diffractive processors use these additional degrees of freedom to increase the number of representations, leaving fewer examples that use them to enhance what a single output can represent. For example, diffractive processors have been shown to operate as universal function approximators (UFAs) for bandlimited functions[21,22]. Universal function approximation provides a mathematical foundation for the expressive power of neural networks, establishing that suitably constructed architectures can approximate broad classes of nonlinear mappings to arbitrary accuracy with sufficient capacity. UFA results also extend to transformers and neural operators, connecting this principle to modern AI applications in sequence processing and scientific prediction. Expanding the function-approximation capacity of optical processors is therefore important for developing optical AI systems that can implement increasingly complex nonlinear mappings within available physical resources. For such optical computing applications, it has also been shown how additional spectral domain processing can enhance the diffractive processor’s representation capacity (complexity of functions that it can implement) or the number of representations the optical processor can form (number of functions the processor can simultaneously approximate)[23,24]. A major opportunity is therefore to use temporal diversity to increase the complexity of the nonlinear functional mapping represented at each optical output. Realizing this opportunity requires a quantitative connection between the encoded computational harmonics of a function, the phase-conditioned optical transformations, and the resulting function approximation accuracy. Establishing this connection would make time a design resource for nonlinear optical computing, with explicit trade-offs among function representation, spatial encoding requirements and latency.

Here, we introduce phase-keyed temporal processing to expand the expressive power of optical computing for universal function approximation. By incorporating phase-encoded keys, an optimized and frozen diffractive processor implements nonlinear input–output mappings without requiring nonlinear optical materials. Our theoretical analysis, numerical simulations and experiments establish two complementary mechanisms for enhancing these nonlinear function representations. First, *input-independent* phase keys condition a common, static/optimized diffractive processor to synthesize distinct sets of complex-valued, spatially varying point-spread functions (PSFs) across time slots. Stated differently, each phase key virtually reconfigures the frozen diffractive processor to have a distinct set of spatially varying PSFs that connect the input to the output aperture. Integrating the resulting output intensities over all time slots combines these independently synthesized coefficient contributions, enabling more accurate approximations of nonlinear functions even when the encoded harmonic set remains fixed. Second, encoding new Fourier harmonics at the input plane in successive time slots expands the available computational frequency support, allowing the optical processor to represent nonlinear functions with richer harmonic content and wider bandwidths. These Fourier frequencies describe how the computed function varies with its input arguments, rather than spatial oscillations of the optical wavefield. The resulting bandwidth enhancement therefore expands the computational representation of nonlinear functions, a capability distinct from manipulating a wavefield’s spatial-frequency spectrum in conventional Fourier optics-based systems. Together, these mechanisms establish time as a resource for increasing both function approximation accuracy and representational capacity, enriching what each output of a single-wavelength linear optical processor can represent.

We experimentally validate phase-keyed temporal processing in two complementary settings: (i) parallel approximation of explicitly specified distinct nonlinear functions and (ii) data-driven video processing. In the first, we experimentally approximate 4,096 distinct nonlinear functions in parallel, with the median normalized root-mean-square error (RMSE) of function approximation decreasing from 0.166 for one time slot to 0.068 for five time slots. In the second set of experiments, a hybrid optical–neural processor classifies 15 video channels in parallel (blindly tested with 21,000 video classifications), improving experimental deepfake video detection accuracy from 93.97% with one time slot to 97.30% with seven when the same video frames are reused across time slots, and to 97.65% when different video frames are supplied to successive time slots. Together, these demonstrations connect enhanced nonlinear function representation to improved performance in learned inference tasks.

Beyond its free-space-based diffractive implementation, this framework can be extended to integrated photonic circuits to expand their expressive power for nonlinear information processing. In an on-chip photonic implementation, phase modulators and suitably configured interferometric networks would implement the input encoding, input-independent phase keys, and time-slot-dependent complex coefficient synthesis, while integration of photodetector outputs across time slots would form the enhanced function approximation. Importantly, the nonlinear dependence on the computational input would arise from phase encoding and square-law detection, while optical propagation remains linear, providing a route to nonlinear function approximation on integrated photonic platforms without relying on nonlinear optical materials.

# Results

Our time-multiplexed diffractive processor architecture, presented in **Figure 2**, assumes an input-independent two-dimensional illumination phase key, or a sufficiently rich frozen bias pattern at the physical encoder plane, for every time slot. The common diffractive optical processor, which remains stationary over time, and the $T$ phase keys are jointly optimized so that time slot $t$ activates a distinct set of complex-valued spatially varying coherent PSFs $\hat{\mathbf{F}}_t \in \mathbb{C}^{N_f \times N_{p,t}}$, executed through the static/optimized diffractive processor. Each argument-dependent encoder at a given time uses a distinct computational Fourier-frequency set $\Lambda_t$. All $N_f$ output detectors operate in parallel in every time slot, and their intensities are integrated over $T$ cycles to simultaneously approximate $N_f$ distinct target nonlinear functions at the output plane of the time-multiplexed diffractive processor that is designed with $T$ unique phase keys.

As we demonstrate in this section, there are two important advantages of this phase-key-conditioned diffractive UFA framework for enhanced function representation: (1) every time slot $t$ has a separately synthesized complex-valued PSF coefficient matrix $\hat{\mathbf{F}}_t$, i.e., $\hat{\mathbf{F}}_t \neq \hat{\mathbf{F}}_s$ for $t \neq s$, which is implemented through a common and static diffractive processor design with $N$ phase degrees of freedom; and (2) every time slot can be programmed to use a distinct encoder frequency set $\Lambda_t$, yielding detector harmonics with enhanced computational frequency diversity given by: $\bigcup_t(\Lambda_t - \Lambda_t)$. When the frequency sets at different time slots vary, the number and outer support of available harmonics to approximate arbitrary nonlinear functions can increase, enhancing the function representation capabilities of the time-multiplexed diffractive optical processor. These computational frequencies describe how the nonlinear functions vary with their input arguments, rather than how the electromagnetic field varies across physical space, and the corresponding harmonics represent mathematical basis functions rather than propagating waves.

## Forward model of a phase key-conditioned optical processor

Our earlier work demonstrated that a coherent diffractive optical processor can be described as a finite Fourier-feature processor[21,22,24]. In a coherent diffractive function approximator, the nonlinear dependence on the computational multi-dimensional input variable $\mathbf{a} = [\mathrm{a}_1, \ldots, \mathrm{a}_D] \in \mathbb{R}^D$ is introduced through phase encoding at the encoder plane (with $N_p$ harmonics, each assigned to an input pixel), whereas the passive, optimized diffractive layers synthesize the complex coefficients through spatially varying coherent PSFs that connect the input encoder plane to the output function plane (with $N_f$ output functions, each assigned to a pixel). For one snapshot at a given time slot $t$, the complex valued spatially varying PSF map $\hat{\mathbf{F}}_t$ has dimensions $N_f \times N_{p,t}$, i.e., $\hat{\mathbf{F}}_t \in \mathbb{C}^{N_f \times N_{p,t}}$. Our former work reported that $T$ independently defined/desired transformations can be performed by the same diffractive processor through illumination phase diversity if the number of trainable degrees of freedom is scaled to $N \gtrsim 2TN_iN_o$, where $N_i$ and $N_o$ refer to the space-bandwidth product at the input and output planes, respectively[25].

At the encoder plane of a time-multiplexed diffractive processor, let’s assume that the computational Fourier-frequency set at a time slot $t$ is given by:

$$\Lambda_t = \{\boldsymbol{\alpha}_{p,t}\}_{p=1}^{N_{p,t}} \subset \mathbb{R}^D, \tag{1}$$

which is assumed to include the DC component, $\alpha = 0$. We can then define the time-dependent phase-encoded feature vector as:

$$\mathbf{x}_t(\mathbf{a}) = \left[\exp\left(j2\pi\boldsymbol{\alpha}_{1,t} \cdot \mathbf{a}\right) \quad \cdots \quad \exp\left(j2\pi\boldsymbol{\alpha}_{N_{p,t},t} \cdot \mathbf{a}\right)\right]^{\mathsf{T}}. \tag{2}$$

An optimized and static/frozen diffractive processor implements, in a snapshot propagation through its volume, the learned complex coefficient matrix corresponding to the spatially varying PSFs at a given time slot $t$, i.e.,

$$\hat{\mathbf{F}}_t = \left[\hat{F}_t(k; p)\right]_{k=1;\, p=1}^{N_f;\, N_{p,t}} \in \mathbb{C}^{N_f \times N_{p,t}}. \tag{3}$$

In our time-multiplexed diffractive processor, to achieve $\hat{\mathbf{F}}_t \neq \hat{\mathbf{F}}_s$ for $t \neq s$, we will use a time-dependent phase key ($b_t(\mathbf{r}')$) that is *independent* of the input argument $\mathbf{a}$, i.e., $\exp[jb_t(\mathbf{r}')] \neq \exp[jb_s(\mathbf{r}')]$ for $t \neq s$. Here, $\mathbf{r}'$ denotes the physical transverse position at the illumination aperture which is axially separated from the encoder plane by $\delta z_1 \geq 0$. For example, if $\delta z_1 = 0$, the phase key plane is co-located with the encoder plane and if $\delta z_1 > 0$, it is located before the encoder plane. Without loss of generality, here we consider a uniform amplitude illumination aperture.

Therefore, in a given time slot $t$, we can write the physical input field as a function of the input argument:

$$u_{in,t}(\mathbf{r};\mathbf{a}) = K_t(\mathbf{r}) \sum_{p=1}^{N_{p,t}} P_{p,t}(\mathbf{r}) \exp\left(j2\pi \boldsymbol{\alpha}_{p,t} \cdot \mathbf{a}\right), \tag{4}$$

where $K_t(\mathbf{r}) = \mathcal{F}_{\delta z_1}\{\exp[jb_t(\mathbf{r}')]\}$ is *independent* of the input argument $\mathbf{a}$, and it refers to the complex field that results from the forward propagation of the phase key $\exp[jb_t(\mathbf{r}')]$ from the illumination aperture (represented by $\mathbf{r}'$) to the encoder plane (represented by $\mathbf{r}$). For example, if $\delta z_1 = 0$, we have $K_t(\mathbf{r}) = \exp[jb_t(\mathbf{r})]$. $P_{p,t}(\mathbf{r})$ is the physical aperture (e.g., a *rect* function) assigned to encoder pixel $p$ in time slot $t$. If we use $\mathcal{L}_{\boldsymbol{\Phi},k,p}$ to denote the coherent optical forward model corresponding to optimized/fixed diffractive layers $\boldsymbol{\Phi}$, connecting input pixel $p$ to the output channel $k$, then we have the encoder phase key-conditioned coherent PSF set given as:

$$\hat{F}_t(k;p) = \mathcal{L}_{\boldsymbol{\Phi},k,p}\left\{P_{p,t}(\mathbf{r})K_t(\mathbf{r})\right\}. \tag{5}$$

This means that a unique spatial phase key at the input illumination aperture, $b_t(\mathbf{r}')$, at a given time slot $t$ can change both the amplitude and phase of the spatially varying PSFs to a desired family of PSF sets, i.e., $\hat{\mathbf{F}}_t = \left[\hat{F}_t(k;p)\right]_{k,p} \in \mathbb{C}^{N_f \times N_{p,t}}$ with $\hat{\mathbf{F}}_t \neq \hat{\mathbf{F}}_s$ for $t \neq s$.

Based on these definitions, at the output of the diffractive processor, complex output fields at a time slot $t$ can be expressed as:

$$\tilde{\mathbf{f}}_t(\mathbf{a}) = \hat{\mathbf{F}}_t \mathbf{x}_t(\mathbf{a}), \tag{6}$$

Therefore, the complex field at the output channel $k$ can be written as:

$$\tilde{f}_{k,t}(\mathbf{a}) = \sum_{p=1}^{N_{p,t}} \hat{F}_t(k;p) \exp\left(j2\pi \boldsymbol{\alpha}_{p,t} \cdot \mathbf{a}\right). \tag{7}$$

Direct square-law detection at the output detector assigned to function/channel $k$ yields:

$$\hat{g}_{k,t}(\mathbf{a}) = \left|\tilde{f}_{k,t}(\mathbf{a})\right|^2. \tag{8}$$

If we assume we use a total of $T$ sequential time slots, each output detector signal will yield:

$$\hat{g}_k^{(T)}(\mathbf{a}) = \sum_{t=1}^{T} \gamma_t \left|\tilde{f}_{k,t}(\mathbf{a})\right|^2 \tag{9}$$

Here, $\gamma_t \geq 0$ is a time slot dependent intensity scaling factor that is proportional to the selected integration time at each time slot. For all $N_f$ output functions/channels of the diffractive processor we get:

$$\hat{\mathbf{g}}^{(T)}(\mathbf{a}) = \sum_{t=1}^{T} \gamma_t \left|\hat{\mathbf{F}}_t \mathbf{x}_t(\mathbf{a})\right|^{\odot 2}. \tag{10}$$

In this notation, $|\cdot|^{\odot 2}$ means elementwise squared magnitude: if $\mathbf{y} = \left[y_1, \ldots, y_{N_f}\right]^{\mathsf{T}}$, then $|\mathbf{y}|^{\odot 2} = \left[|y_1|^2, \ldots, \left|y_{N_f}\right|^2\right]^{\mathsf{T}}$; this notation compactly represents the simultaneous square-law intensity readout of all $N_f$ detectors at the output. The following intensity-readout formulation applies to nonnegative real-valued target nonlinear functions. Signed target functions require a specified differential or offset-corrected intensity readout, following the approach of earlier work[22].

For arbitrary, independently set phase-conditioned complex valued PSF sets, $\hat{\mathbf{F}}_t \in \mathbb{C}^{N_f \times N_p}$ where $t = 1,2,\ldots,T$, the appropriate phase-only diffractive-feature design heuristic is given by[25]:

$$N \gtrsim 2TN_fN_p \tag{11}$$

Eq. (11) indicates that to be able to achieve a desired set of spatially varying PSFs (with $\hat{\mathbf{F}}_t \neq \hat{\mathbf{F}}_s$ for $t \neq s$) under each input-independent phase key term ($b_{t=1,2\ldots,T}(\mathbf{r}')$), we need $N \gtrsim 2N_f \sum_{t=1}^{T} N_{p,t}$ (which can be simplified as $N \gtrsim 2TN_fN_p$ if $N_{p,t} = N_p$) at the phase-only diffractive optical processor layers. This is a sufficient design rule for accurate synthesis of arbitrary, mutually independent optical transformations at each time slot, $t = 1,2,\ldots,T$.

For a general $D$-variate nonlinear function with $\mathbf{a} = [\mathrm{a}_1, \ldots, \mathrm{a}_D] \in \mathbb{R}^D$ expanded on a tensor-product Fourier grid with nonuniform frequency samples, $F_d$, along different dimensions,[22] the number of required Fourier features scales as $\prod_{d=1}^{D} F_d$. For a phase key-conditioned time-multiplexed diffractive optical processor, this scaling condition can be simplified as $\sum_{t=1}^{T} N_{p,t} \gtrsim \prod_{d=1}^{D} F_d$. Assuming uniform frequency samples along different dimensions of each nonlinear function (i.e., $F_d = F$) and $N_{p,t} = N_p$, we can further simplify this condition as:

$$T \gtrsim F^D/N_p \quad (12)$$

Therefore, phase key-conditioned time multiplexing in a diffractive function approximator does not remove the worst-case curse of dimensionality set by $\prod_{d=1}^{D} F_d$; however, it trades exponential spatial width for temporal latency. The independently prescribed spatially varying PSFs ($\hat{\mathbf{F}}_t$) associated with these time slots are synthesized through phase-key multiplexing according to the resource scaling described in Eq. (11).

Equation (12) reveals that, for target functions with a fixed Fourier-feature requirement, $F^D$, the number of encoder pixels per time slot can be reduced in exchange for additional frames. **Figure 3** directly examines this tradeoff for one-dimensional arguments ($D = 1$, $\mathbf{a} = [\mathrm{a}]$), so that $F = N_\alpha$ and Eq. (12) simplifies to $T \gtrsim N_\alpha/N_p$. In our simulated designs, $N_p$ represents the number of encoded harmonic patches per time slot. We set equal integration times $\gamma_t = 1/T$ and synthesize $N_f$ target functions from the harmonic set $\Lambda = \{0, \dots, N_\alpha - 1\}$ through:

$$f_k(\mathrm{a}) = \sum_{\alpha \in \Lambda} F(k; \alpha) \exp(j2\pi\alpha \mathrm{a})$$

$$g_k(\mathrm{a}) = |f_k(\mathrm{a})|^2.$$

The harmonic set $\Lambda$ is divided evenly across the $T$ slots, so that time slot $t$ encodes $\Lambda_t = \Lambda_t^{\text{patch}} \cup \{0\}$, with $\Lambda_t^{\text{patch}} = \{(t-1)N_p, \dots, tN_p - 1\}$ where $N_p = N_\alpha/T$, and the DC component $\{0\}$ is provided e.g., by the input-independent transparent background of the encoder plane. **Figure 3a** displays sample phase keys and encoding patterns of such an optical processor design that encodes $N_p = 25$ harmonics each slot with $T = 4$ total time slots ($N_\alpha = 100$). More information about the arrangement of the encoded harmonics and min-max normalization that maps the detector intensity measurements to the range of the target functions is provided in the **Methods** section. This design approximates $N_f = 1024$ distinct target nonlinear functions and employs a 3-layer static diffractive processor with a fixed feature budget $N = 2N_\alpha N_f$, which is the same for every $T$. **Figure 3b** reports function approximation RMSE for $N_f = 1024$ distinct target nonlinear functions with $N_\alpha = 60$, $N_\alpha = 80$, and $N_\alpha = 100$ across several values of $T$. The figure reveals that dividing the encoded harmonics more finely among the slots, that is, increasing $T$, reduces approximation RMSE roughly monotonically. In addition, expanding the diffractive processor by increasing the number of layers, K, while maintaining the same feature budget, improves function approximation accuracy significantly. **Figure 4** illustrates sample approximations of distinct target nonlinear functions synthesized with $N_\alpha = 60$, $N_\alpha = 80$, and $N_\alpha = 100$ harmonics for models with $T = 1, 2, 5$ total time slots and a 2-layer diffractive processor. As in **Figure 3b**, these models divide the target function harmonics uniformly across the $T$ slots. The function approximations (blue curves) are closely aligned with the ground truth functions (red dashed curves), with RMSE improving as the total number of time slots increases.

## Frequency capacity of a phase key-conditioned diffractive optical processor

Based on Eq. (2), a time slot-specific input feature can be written as:

$$x_{p,t}(\mathbf{a}) = \exp\left(j2\pi\boldsymbol{\alpha}_{p,t} \cdot \mathbf{a}\right). \tag{13}$$

Expanding Eq. (10) gives

$$\hat{g}_k^{(T)}(\mathbf{a}) = \sum_{t=1}^{T} \gamma_t \sum_{p=1}^{N_{p,t}} \sum_{q=1}^{N_{p,t}} \hat{F}_t(k; p)\hat{F}_t(k; q)^* \exp\left[j2\pi\left(\boldsymbol{\alpha}_{p,t} - \boldsymbol{\alpha}_{q,t}\right) \cdot \mathbf{a}\right]. \tag{14}$$

Therefore, the output detector frequency set contributed by time slot $t$ can be written as:

$$\Omega_t = \Lambda_t - \Lambda_t = \{\boldsymbol{\alpha}_{p,t} - \boldsymbol{\alpha}_{q,t}\}_{p,q} \tag{15}$$

The total sequentially available detector support over the entire integration window $[1 : T]$ is given by:

$$\Omega_{(T)} = \bigcup_{t=1}^{T} (\Lambda_t - \Lambda_t). \tag{16}$$

For a detector harmonic $\boldsymbol{\nu} \in \Omega_{(T)}$, i.e., $\boldsymbol{\alpha}_{p,t} - \boldsymbol{\alpha}_{q,t} = \boldsymbol{\nu}$, the phase key-conditioning synthesized complex Fourier coefficient can be written as

$$C_k(\boldsymbol{\nu}) = \sum_{t=1}^{T} \sum_{\substack{p,q: \\ \boldsymbol{\alpha}_{p,t} - \boldsymbol{\alpha}_{q,t} = \boldsymbol{\nu}}} \gamma_t \, \hat{F}_t(k; p)\hat{F}_t(k; q)^*. \tag{17A}$$

where

$$\hat{g}_k^{(T)}(\mathbf{a}) = \sum_{\mathbf{v} \in \Omega_{(T)}} C_k(\mathbf{v}) \exp[j2\pi \mathbf{v} \cdot \mathbf{a}] \tag{17B}$$

Therefore, a harmonic repeated in multiple time slots receives independently programmable and time slot-specific coefficient contributions.

The cardinality of $\Omega_{(T)}$ (including the DC term) is bounded by:

$$\left|\Omega_{(T)}\right| \leq 1 + \sum_{t=1}^{T} N_{p,t} \left(N_{p,t} - 1\right). \tag{18}$$

If we assume $N_{p,t}$ is uniform across time, we have $N_{p,t} = N_p$, which yields:

$$\left|\Omega_{(T)}\right| \leq 1 + TN_p\left(N_p - 1\right). \tag{19}$$

Furthermore, the output detector-level computational bandwidth of a time-multiplexed diffractive function approximator can be given as:

$$B_T = \max_{1 \leq t \leq T} \max_{p,q} \parallel \boldsymbol{\alpha}_{p,t} - \boldsymbol{\alpha}_{q,t} \parallel. \tag{20}$$

Equations (14-20) indicate that a phase key-conditioned time-multiplexed diffractive function approximator can independently increase: (1) the number/density of harmonics inside the support through $\Omega_{(T)} = \bigcup_{t=1}^{T} (\Lambda_t - \Lambda_t)$; and (2) the outer bandwidth through $B_T = \max_{1 \leq t \leq T} \max_{p,q} \parallel \boldsymbol{\alpha}_{p,t} - \boldsymbol{\alpha}_{q,t} \parallel$.

To demonstrate these claims, **Figure 5** compares function approximation accuracy between two encoding strategies that both encode a fixed $N_p = 12$ harmonic-encoding patches in each slot. The first strategy, termed harmonic time multiplexing, encodes harmonic set $\Lambda_t = \{(t-1)N_p, \ldots, tN_p - 1\} \cup \{0\}$ in slot $t$, where $\{0\}$ comes from the transparent encoder background, mimicking a typical spatial light modulator-based experiment with input independent background pixels with $\alpha = 0$. The second strategy, termed static harmonic encoding, encodes the same harmonics $\Lambda_t = \Lambda_{\text{static}} = \{0, \ldots, N_p - 1\}$ every time slot. We consider the case when the target nonlinear functions are synthesized from $N_\alpha = 60 > N_p$. **Figure 5a** shows that the harmonic time multiplexing strategy (orange curve) improves the correlation with the ground truth nonlinear functions with every additional time slot, as expected from our theory. In contrast, the static harmonic encoding strategy (blue curve) fails to improve the approximation’s correlation with the target nonlinear function through more time slots, which is also expected since we have $N_\alpha > N_p$ and therefore for every $T$, the target harmonics above $N_p - 1$ remain outside the available support. On the other hand, the harmonic time multiplexing strategy introduces the harmonics $\pm\alpha_{p,t}$ in each additional slot through the cross terms with the DC component. This enables the full detector harmonic set $\Omega_{(T)}$ to cover the support of target function $g_k(\mathrm{a})$ once $TN_p \geq N_\alpha$. **Figure 5b** further highlights this contrast through two sample nonlinear function approximations in both strategies. The approximations that employ the harmonic time multiplexing strategy form a better fit to the target nonlinear function (black curve) with each additional time slot, whereas the static harmonic encoding strategy fails to fit the higher-frequency oscillations due to the limited set of harmonics encoded. These designs employed a 3-layer diffractive network with a feature budget $N = 2N_\alpha N_f$.

As illustrated in these numerical simulations, when $N_p < N_\alpha$, the static harmonic encoding strategy fails to represent the target harmonics outside the constant harmonic set being encoded each time slot. However, when $N_p = N_\alpha$, allowing static set $\Lambda$ to fully cover the target’s harmonics, additional time slots drastically reduce approximation error as displayed in **Figure 3c**. In this case, additional time slots do not provide the benefit of introducing detector harmonics since $\Omega_{(T)} = \Omega_1$, but instead, the reduction in approximation error stems from Eq. (17A), where each detector harmonic receives an independently synthesized coefficient at each time slot. For these designs, the diffractive processor has a feature budget set to $N = 2N_\alpha N_f$ , matching the encoding strategy in **Figure 3b** for a given value of $N_\alpha$. At the cost of optical hardware, that is, the increased number of pixels on the encoder plane, this strategy demonstrates that even when more time slots do not contribute additional harmonics, nonlinear function approximation error still decreases through further phase-key conditioning of the diffractive processor. As each phase key conditions the processor to develop a unique set of complex-valued spatially varying PSFs, increasing the number of available PSF sets at each detector region enables the system to form more accurate approximations. **Figure S1** provides further direct comparison of the two strategies under a fixed diffractive phase feature budget. When allowed to have $N_p = N_\alpha$, static encoding generally outperforms harmonic time multiplexing. However, splitting the harmonics across time slots can reduce its encoding pixels to $N_\alpha/T$ in each slot.

## Function approximation error bounds of a phase key-conditioned diffractive optical processor

Let the truncated target/ground-truth slot-$t$ complex field at the output channel $k$ be written as:

$$f_{k,t}(\mathbf{a}) = \sum_{p=1}^{N_{p,t}} F_t(k;p)\exp\left(j2\pi\boldsymbol{\alpha}_{p,t}\cdot\mathbf{a}\right). \tag{21}$$

Similarly, we can define the truncated target/ground-truth intensity function assigned to the output channel $k$ integrated over $[1:T]$ as:

$$g_{k,T}(\mathbf{a}) = \sum_{t=1}^{T} \gamma_t \left|f_{k,t}(\mathbf{a})\right|^2 \tag{22}$$

The residual error at the output channel $k$ due to truncated representation (*repr.*) of the target function $g_k(\mathbf{a})$ can be expressed as:

$$E_{repr,k}^{(T)} = \| g_k - g_{k,T} \|_{\infty,C} \leq \sum_{\mathbf{v}\notin\Omega_{(T)}} |G_k(\mathbf{v})| \tag{23}$$

where $G_k(\mathbf{v})$ denote the target Fourier coefficients of $g_k(\mathbf{a})$, $\mathbf{a} \in C \subset \mathbb{R}^D$ and $C$ is the compact domain of interest for each target function $g_k(\mathbf{a})$. Here, $g_{k,T}$ denotes the Fourier truncation of $g_k$ to $\Omega_{(T)}$, and we assume that the target Fourier expansion represents $g_k$ on $C$ and has absolutely summable coefficients.

For a given time slot, $t$, we can define the spatially varying PSF coefficient synthesis error as:

$$c_{k,t,p} = F_t(k;p) - \hat{F}_t(k;p). \tag{24}$$

In each time slot $t$, the field error obeys[22]:

$$\epsilon_{k,t} = \| f_{k,t} - \tilde{f}_{k,t} \|_{\infty,C} \leq \sum_{p=1}^{N_{p,t}} \left|c_{k,t,p}\right| \equiv E_{PSF,k,t}. \tag{25}$$

If we also include encoder/key phase errors ($E_{\phi,k,t}$) and miscellaneous optical hardware errors/imperfections ($E_{misc,k,t}$), we can write:

$$\epsilon_{k,t} \leq E_{PSF,k,t} + E_{\phi,k,t} + E_{misc,k,t}. \tag{26}$$

The output intensity-based error at each time slot $t$ satisfies[22]:

$$\| \left|f_{k,t}\right|^2 - \left|\tilde{f}_{k,t}\right|^2 \|_{\infty,C} \leq 2\epsilon_{k,t} \| f_{k,t} \|_{\infty,C} + \epsilon_{k,t}^2. \tag{27}$$

For the desired target intensity function error bound, we can write:

$$\| g_{k,T} - \hat{g}_k^{(T)} \|_{\infty,C} \leq \sum_{t=1}^{T} \gamma_t \left[2\epsilon_{k,t} \| f_{k,t} \|_{\infty,C} + \epsilon_{k,t}^2\right]. \tag{28}$$

For an arbitrary target $g_k(\mathbf{a})$, the complete deterministic error budget can be written to include the truncation related representation error, i.e.,

$$\| g_k - \hat{g}_k^{(T)} \|_{\infty,C} \leq E_{repr,k}^{(T)} + \sum_{t=1}^{T} \gamma_t \left[2\epsilon_{k,t} \| f_{k,t} \|_{\infty,C} + \epsilon_{k,t}^2\right]. \tag{29}$$

Equations (23-29) indicate that the representation/truncation residual error could be reduced as new computational frequency channels are added, while the per-channel PSF errors must remain sufficiently small, which is why the scaling $N \gtrsim 2N_f \sum_{t=1}^{T} N_{p,t} = 2TN_fN_p$ is central for the success of a phase key-conditioned time-multiplexed diffractive processor, where $N_{p,t} = N_p$ is assumed for simplicity.

The simulated results presented above in earlier sub-sections also highlight each error term in Eq. (29). In **Figures 3 and 4**, $\Omega_{(T)}$ contains the entire support of the target functions at every $T$; therefore, the representation error is zero and the reduction in approximation error with each added time slot mainly comes from the PSF synthesis term. In this case, each additional frame contributes another independent, frame-specific distinct PSF set, which improves the approximation capability of the optical processor. In **Figure 5**, the static harmonic encoding strategy is not able to represent harmonics in the target since we have $N_p < N_\alpha$, leading to a fixed representation error. The harmonic time multiplexing strategy, however, successfully covers the harmonics of the target function and therefore brings $E_{repr} = 0$ once the total number of time slots reaches $T = N_\alpha / N_p$.

As detailed in the **Methods** section, a direct end-to-end objective/loss function for jointly optimizing the common diffractive layers $\boldsymbol{\Phi}$ of an optical processor and the optimizable phase keys $\{b_t\}$, can be written as:

$$\mathcal{L}_{UFA} = \mathbb{E}_{\mathbf{a}} \left[ \frac{1}{N_f} \sum_{k=1}^{N_f} \left| g_k(\mathbf{a}) - \mathcal{N} \left\{ \sum_{t=1}^{T} \gamma_t \left| \mathcal{D}_{\boldsymbol{\Phi},k} \{ K_t \, u_{enc,t}(\mathbf{a}) \} \right|^2 \right\} \right|^2 \right]. \tag{30}$$

Here $\mathcal{D}_{\boldsymbol{\Phi},k}$ refers to the optical forward model of the diffractive processor for the output channel $k$, $u_{enc,t}(\mathbf{a})$ refers to the input argument-dependent complex field at the encoder plane before multiplication by $K_t$, and $K_t$ represents the input-*independent* complex field that results from the forward propagation of the phase key $\exp[jb_t]$. A normalization transform, $\mathcal{N}$, maps the detectors’ raw optical intensity measurements to the target function range. When the target PSF matrices $\mathbf{F}_t$ are explicitly known, an alternative loss term can also include the PSF synthesis error, i.e.,

$$\mathcal{L} = \lambda_{\text{UFA}} \mathcal{L}_{UFA} + \lambda_{\text{PSF}} \frac{1}{T} \sum_{t=1}^{T} \| \mathbf{F}_t - \hat{\mathbf{F}}_t \|_F^2. \tag{31}$$

where $\lambda_{\text{PSF}}$ and $\lambda_{\text{UFA}}$ are variables that can be used to emphasize or deemphasize the PSF loss vs. the nonlinear function approximation loss, respectively. See the **Methods** section for further details.

## Experimental demonstration

### Phase-keyed time-domain diffractive processor for universal function approximation

To experimentally validate this work, we design a phase-keyed diffractive processor network to approximate 4096 distinct target nonlinear functions through an encoder-decoder (E+D) structure. As shown in **Figure 6a**, this architecture consists of a learned *time-dependent*, *input-independent* decoder phase bias, $\mathcal{D}_t$, that is superimposed onto the encoder plane. The time-dependent decoder therefore acts as a frozen bias on the input plane and serves as part of $K_t$. The target functions are synthesized from a harmonic set $\Lambda = \{0,1,2,3\}$. $\Lambda$ is encoded onto the encoder/decoder plane in a 2x2 patch (outlined in yellow dashed line) in every time slot so that $\Omega_{(T)} = \Omega_1$. This patch is spatially copied and tiled in a 3x3 pattern to extend the spatial reach of the encoder. The experiment setup is displayed in **Figure 6b**, where two phase-only SLMs are employed to implement the phase key and the encoder/decoder phase patterns. The system operates under a coherent laser source illumination with wavelength $\lambda = 635\text{nm}$. The detector plane consists of a CMOS image sensor that groups each detector into a 4 by 4 square pixel region with each pixel size being ~6 µm; see the **Methods** for details.

Using the same set of 4096 distinct target functions randomly generated from $\Lambda$, we trained models with $T = 1,2,3, \text{and } 5$ total time slots and evaluated their performance using the same experimental setup. **Figures 7a, 7b, 7c** display zero shot performance (blue), performance after in situ training (green), and the digitally simulated performance (orange). **Figure 7a** shows the function approximation RMSE distribution over all 4096 functions after normalizing both the target and approximation to a $[0,1]$ range. The zero shot models’ performance ranges from a median RMSE of 0.240, for a single slot, to 0.122 for 5 slots. Applying in situ training (see the **Methods** for details) notably reduces function error by 31-46% across the models, bringing median RMSE to 0.166 for a single slot and 0.068 for $T = 5$ slots. In addition, in situ optimization narrowed the spread of the error distribution, shrinking both the 25% and 75% quartiles (box boundaries) and 5% and 95% percentiles (whiskers). **Figures 7b and 7c** highlight the monotonic improvement in function approximation RMSE and inference-ground truth correlation when increasing the number of time slots. We note that the improvement trend shown from the experimental implementation closely mirrors the simulated, noiseless model’s trend, strongly suggesting additional slots do boost the nonlinear function representation capacity and do not simply average noise. These subfigures also display how in situ training produces a more consistent and experimentally repeatable model as the error bars, over three independent evaluations, decrease significantly compared to the zero shot baseline. Sample function approximations taken from the $T = 5$ experimental model’s $5^{\text{th}}$ percentile, median, and $95^{\text{th}}$ percentile approximation RMSE are displayed in **Figure 7d**. With each additional time slot, the approximation generally develops a better fit to the target function (black curve). After in situ learning, we see the diffractive processor’s approximation align much closer with ground truth, matching the sharper peaks and valleys the zero shot model missed.

More sample approximations based on $T = 2$ and $T = 3$ experimental models’ percentiles are available in **Supplementary Figures S2 and S3**. **Figure 7e** displays the evolution of approximation RMSE during the in situ training process for the $T = 5$ model. By the final iteration, the approximation RMSE had decreased to less than half of the starting error for this model.

## Multiplexed video processing using a phase-keyed time-domain diffractive processor

The target functions approximated above can be described analytically through a known mathematical relationship between the input and output. Diffractive processors, however, are also well suited for many large-scale machine vision and AI inference tasks, as they leverage spatial parallelism and multiplexing[26–30]. In such tasks, the input–output relationship cannot be expressed analytically; instead, a high-dimensional nonlinear mapping must be learned from data.

To demonstrate that our phase-keyed temporal processing framework offers an expressivity advantage in such data-driven machine vision tasks, we selected deepfake video detection as a case study. Hybrid optical-neural deepfake detectors have recently reached state-of-the-art accuracy and sensitivity on synthetic videos ranging from those produced by facial-manipulation engines to those generated by modern generative models[27]. The deepfake detector used here comprises a time-conditioned encoder and a phase-keyed time-domain diffractive processor (**Figure 8a**). Unlike the preceding sections, where the harmonics in $\Lambda_t = \{\alpha_{p,\mathrm{t}}\}$ were each phase-encoded onto a region at the encoder plane, here, the encoder is a time-conditioned neural network, $\mathcal{E}_t$, which is trained jointly with the diffractive processor in an end-to-end manner. The digital encoding pipeline of the deepfake detector is illustrated in **Figure 8b**. At each time slot $t$, $M_t$ frames $\{S_{v,t,m}\}_{m=1}^{M_t}$ are randomly sampled from a video $v$ that is under test (see **Methods** for details), and each frame is then encoded by $\mathcal{E}_t$. The encoded phase patterns of all $M_t$ frames from the $N_v$ multiplexed videos are then tiled across the encoder (SLM) plane, and the learned, time slot-dependent, input-independent decoder phase bias $\mathcal{D}_t$ is superimposed onto them, following the same encoder-decoder structure described in the previous section (**Figure 8a**). The resulting SLM phase patterns propagate over a distance $\delta z_2$ to reach the video detector plane. Each video $v$ is assigned a pair of detector regions (output channels), and a differential intensity readout is used for binary classification. Here, the function approximation is defined by $\hat{g}_v^{(T)} = \mathrm{sgn}(\hat{g}_v{}^{+} - \hat{g}_v{}^{-})$, where $\mathrm{sgn}(\cdot)$ denotes the sign function with the convention $\mathrm{sgn}(0) = +1$, so that tied readouts are assigned to the fake class, giving +1 for fake and -1 for real videos (**Figure 8a**). Each $\hat{g}_v{}^{\pm}$ is formed by integrating the intensity readout of its detector region over all $T$ time slots, $\hat{g}_v^{\pm} = \sum_{t=1}^{T} \gamma_t \hat{g}_{v,t}^{\pm}$, where $\gamma_t \geq 0$ is the time slot-dependent intensity scaling factor, proportional to the integration time of each slot, as defined in Eq. (9).

The deepfake detector is trained in silico using a crosstalk-aware spatially multiplexed forward model (see **Methods**). The optimized in silico model is then transferred to the experimental setup shown in **Figure 8c**. All tests, in simulation and in experiment, use $N_v = 15$ multiplexed video channels, and the experimental results are obtained from the same setup in a zero shot manner, without any further in situ training. The blind test set is a balanced test partition of the DeepSpeak dataset[31], comprising 105 real and 105 fake videos, where the frames of each video are sampled 100 times, yielding 21,000 blind testing instances for the $N_v = 15$ video-channel evaluation. These 21,000 instances were distributed across the $N_v = 15$ channels, yielding 1,400 optical instances per channel, balanced over the 210 unique source videos.

The phase-keyed time-domain deepfake video detector can be operated in two modes, which differ in how video frames are assigned to the time slots. In the shared-frame mode, the same set of $M = M_{t=1 \ldots T} = 12$ frames is encoded in every time slot $t = 1, \ldots, T$. In the time-varied mode, a distinct set of $M_t$ frames is encoded in each time slot, so that a single inference draws on up to $M = \sum_t M_t$ frames of the video under test. Therefore, the time-varied mode can be better suited to longer videos. **Figure 9** summarizes the experimental and in silico classification performance averaged over $N_v$ video channels as a function of the number of time slots, $T$. For the $T = 1$ processor, the mean accuracy over $N_v = 15$ channels was 94.24% and 93.97% in simulation and experiment, respectively. In the shared-frame mode (**Figure 9a**), the accuracy increases monotonically as a function of $T$, reaching 97.37% and 97.30% for $T = 7$ in simulation and experiment, respectively. As in any binary classifier, sensitivity and specificity trade off against each other: from $T = 1$ to $T = 7$, the experimental specificity rises by ~8 percentage points (from 90.27% to 98.27%), whereas the sensitivity drops only slightly, from 97.67% to 96.33%. Since the rise in specificity is much larger than the drop in sensitivity, and the blind test set is balanced, the accuracy improves by 3.33 percentage points (from 93.97% to 97.30%). The separation between the output score distributions of real and fake videos also improves with increased time, with the AUROC increasing from 0.9834 to 0.9971 and $D_{KS}$ from 0.885 to 0.950. The same trends hold for the time-varied mode (**Figure 9b**), where the gains are larger, as each time slot draws on a distinct set of frames from the video under test: from $T = 1$ to $T = 7$, the experimental specificity rises by ~9 percentage points (from 90.27% to 99.35%), the sensitivity drops from 97.67% to 95.95%, and the accuracy improves by 3.68 percentage points, reaching 97.65% experimentally (97.67% in simulation). The time-varied mode also outperforms the shared-frame mode at every $T > 1$, with experimental accuracies of 97.15% versus 96.58% at $T = 3$ and 97.65% versus 97.30% at $T = 7$, along with an AUROC of 0.9976 and $D_{KS}$ of 0.957 at $T = 7$. In both modes, the experimental results closely follow the in silico predictions, with accuracy differences below 0.3 percentage points for every $T$, even though the model was transferred to the experimental setup in a zero shot manner.

**Figure 10** further illustrates the channel-wise performance of the $T = 7$ model in the time-varied mode, in simulation and experiment. All $N_v = 15$ spatially multiplexed video channels perform almost identically, with every channel lying close to the channel-averaged mean (dashed lines) in all five metrics. The experimental accuracy has a standard deviation of only 0.13 percentage points across channels, ranging from 97.43% (channel 4) to 97.93% (channel 10), compared with 0.21 percentage points in simulation, ranging from 97.29% (channels 4 and 12) to 97.93% (channels 5 and 10). The AUROC and $D_{KS}$ of the individual channels likewise remain close to their means of 0.9976 and 0.957, respectively. Therefore, the independent video channels act as essentially identical classifiers, and multiplexing $N_v = 15$ videos onto the same phase-keyed time-domain diffractive processor does not compromise the classification performance of any individual channel. The same channel-wise uniformity is observed for the $T = 3$ model, as shown in **Supplementary Figure S4.**

## Discussion

In this work, we demonstrate how temporally phase-keying a diffractive processor increases its representation capacity as a universal function approximator. Building on previous works that show that diffractive networks execute learned PSF sets, we derive analytically two important ways that temporal phase-keying expands the representation capability of this system. First, through a time-dependent phase key, a static diffractive processor can be conditioned to produce and execute an independent PSF set for each time slot. Then, by incoherently summing the output field intensities from the diffractive volume of all time slots, the constructed function approximation becomes more accurate than what a single snapshot can achieve. Second, by pairing each phase key with a time-dependent set of encoded Fourier harmonics on the input plane, every time slot can introduce additional harmonics which the network can use to approximate a target function. In this way, each additional time slot serves to expand the bandwidth of the approximation formed by the diffractive processor, increasing the representation capacity of the system through time. To show these effects, we present digitally simulated results in **Figures 3-5** that illustrate both ways that phase key temporal processing can boost representation capacity. We experimentally validated these results by designing a phase-keyed diffractive processor in an encoder-decoder architecture, as shown in **Figure 6**, to approximate 4096 distinct target nonlinear functions. In this experiment, integrating output intensities over all time slots proved to monotonically decrease function approximation error (**Figure 7**). Our video processing experiments extend this temporal framework to nonlinear decision functions learned from data. Importantly, classification improves in the shared-frame mode, where all time slots receive the same set of video frames, demonstrating that the hybrid optical–neural system benefits from time-conditioned processing even without additional video frame observations. Supplying different video frames in successive time slots provides a further improvement as demonstrated in our **Results**, combining the benefit of temporal processing with access to additional information from the video under test.

The significance of optical universal function approximation for modern AI lies in its potential to provide a common physical framework for implementing diverse nonlinear mappings, whether prescribed analytically or learned from data. Phase-keyed temporal processing advances this goal by using time to enrich the nonlinear mapping formed at each optical output without requiring nonlinear optical materials. This suggests a route toward optical/photonic AI architectures in which representational capacity is matched to task complexity through explicit trade-offs among spatial resources, approximation accuracy and inference latency.

Our analysis provides a design framework for allocating optical and temporal resources according to the demands of a target function. When the available computational frequency support already covers the target, additional phase-conditioned spatially varying PSF sets can improve function approximation accuracy within that support. When target harmonics lie outside it, the encoder schedule must introduce the missing computational frequencies to reduce the corresponding function representation error. The approximation-error budget further distinguishes these representational limitations from PSF-synthesis errors and optical implementation imperfections. The resulting design problem is therefore to select the temporal encoding schedule, per-slot encoding width and diffractive degrees of freedom jointly, matching the desired nonlinear function representation to the available spatial resources and latency budget.

These results establish temporal optical processing as a resource for expanding the computational Fourier representation of nonlinear functions. At a fixed output detector, higher computational frequencies describe more rapid variation of the response with the encoded input argument, rather than finer spatial oscillations of the optical field. Phase-key conditioning provides independently synthesized complex valued PSF sets across time slots, while varying the encoded harmonic sets can enlarge the computational frequency support of the integrated output. The resulting bandwidth enhancement therefore expands the family of nonlinear input–output mappings accessible through a linear optical processor at a single wavelength.

This work is a part of a wider array of optical engineering applications that boost the degrees of freedom of an optical system to either enhance its representation capabilities or grow the number of representations it can produce (**Figure 1**). While spectral-domain processing is a more common, alternative path for increasing degrees of freedom of an optical system due to optical parallelism, time-domain offers the key benefits of single-wavelength operation and on-the-fly reconfigurability. Ultimately, the choice of which domain to source additional degrees of freedom from depends on the application and whether time or bandwidth is a greater constraint.

More broadly, phase-keyed temporal processing also offers a route to expanding the expressive power of integrated photonic circuits for nonlinear information processing. An on-chip implementation could combine phase-encoded inputs, input-independent phase keys and programmable linear interferometric networks to synthesize time-slot-dependent complex coefficient sets, with photodetector outputs integrated across time slots. Importantly, such an implementation would approximate nonlinear functions without relying on nonlinear optical materials: the nonlinear dependence on the computational input would arise from phase encoding and square-law detection, while optical propagation remains linear. Distributing the encoded Fourier harmonics across time slots could also reduce the number of simultaneously required input encoding channels at the expense of temporal latency, extending the spatial–temporal resource trade-off to on-chip function approximation.

Since our optical experiments employed reconfigurable SLMs to display the phase modulation planes, fabrication of static diffractive layers for the phase-keyed processor was left unexplored in this work and represents an important direction for future work. Various tasks such as image classification, information storage, and holographic imaging stand to especially benefit from expanded temporal degrees of freedom due to the potential to extract a richer representation of a static input over time. Taken together, these results establish a design principle in which spatial parallelism supports the simultaneous evaluation of many distinct nonlinear functions, while phase-keyed temporal processing enriches the nonlinear function mapping represented at each output. This joint use of space and time provides a route to expanding the expressive power of optical computation through linear optical propagation, without relying on nonlinear optical materials.

# Methods

## Optical forward model

The time-independent diffractive processor consists of $K$ diffractive layers, $L_1, L_2, \ldots, L_K$, where the width of a single diffractive layer is set by the total feature budget of the diffractive processor, $N$, and diffractive feature size, $dx$, through $W_{Layer} = dx \cdot \sqrt{N/K}$ . The size of the time-dependent phase keys was chosen to match the diffractive layers, $W_{Key} = W_{Layer}$. The digitally simulated system used a diffractive feature size of $dx \approx 0.55\lambda$ with an operating wavelength $\lambda = 550\text{nm}$. The distance between all adjacent planes in the system, including interlayer spacing in the diffractive processor, was set to $\delta z_1 = \delta z_2 = \delta z_3 = \delta z_L \approx 22\lambda$. The diffractive layers, phase keys, and the encoding plane were modeled as thin phase-only modulation transparencies. Free space wave propagation between parallel planes separated by axial distance $l$ for both UFA and deepfake video detector tasks was modeled through the Angular Spectrum Method (ASM), as given by Eq. (32):

$$u(x,y,z+l) = \mathcal{F}^{-1}\left\{H(f_x,f_y;l)\cdot\mathcal{F}\{u(x,y,z)\}\right\} \tag{32}$$

where $u(x,y,z+l)$ is the complex field amplitude after propagation. Here, $\mathcal{F}$ and $\mathcal{F}^{-1}$ represent forward and inverse Fourier transforms, respectively, and $H(f_x,f_y;l)$ is the free space transfer function[32] :

$$H(f_x,f_y;l) = \begin{cases} \exp\left(j\dfrac{2\pi}{\lambda}l\sqrt{1-(\lambda f_x)^2-(\lambda f_y)^2}\right), & f_x^2+f_y^2 \leq \lambda^{-2} \\ 0, & f_x^2+f_y^2 > \lambda^{-2} \end{cases} \tag{33}$$

At the input/encoder plane, an input value, $\mathrm{a}$, is encoded by a time-dependent harmonic set $\Lambda_t$. During slot $t$, each patch-assigned harmonic in $\Lambda_t$ is assigned a square encoding region as illustrated in **Figure 3a**. The encoded patches are centered inside an unmodulated transparent background which supplies the $\alpha = 0$ (DC) component. The encoding patches are rasterized in ascending order of their assigned harmonics, from the top-left to the bottom-right region. At the output/detector plane, each square detector region assigned to function $k$ has width $d \approx \lambda$ with adjacent detectors spaced $d_p \approx 2\lambda$ center to center. We note that while the derivation in Eqs. (27)-(29) is written for a single mode, the area-integrated readout used in simulations and experiments follows by replacing $|\cdot|^2$ with $\|\cdot\|^2$. The unnormalized function approximation is constructed by averaging the intensity readout of detectors across all time slots, $\hat{g}_k^{(T)}(\mathrm{a}) = \sum_{t=1}^{T}\gamma_t\left|\tilde{f}_{k,t}(\mathrm{a})\right|^2$ with $\gamma_t = 1/T$. The final function approximation, $\bar{g}_k^{(T)}(\mathrm{a})$, is formed by applying global min-max normalization to $\hat{g}_k^{(T)}(\mathrm{a})$ in order to convert raw optical intensity units to the normalized target function’s range, as given by Eq. (34):

$$\bar{g}_k^{(T)}(\mathrm{a}) = \mathcal{N}(\hat{g}_k^{(T)}(\mathrm{a})) = \frac{\hat{g}_k^{(T)}(\mathrm{a})-\hat{g}_{\min}}{\hat{g}_{\max}-\hat{g}_{\min}} \tag{34}$$

where $\hat{g}_{\min} = \min\limits_{k}\min\limits_{\mathrm{a}}\hat{g}_k^{(T)}(\mathrm{a})$ and $\hat{g}_{\max} = \max\limits_{k}\max\limits_{\mathrm{a}}\hat{g}_k^{(T)}(\mathrm{a})$.

## Evaluation metrics

The average function approximation RMSE across $N_f$ target functions is given by

$$\text{Average RMSE} = \frac{1}{N_f}\sum_{k=1}^{N_f}\sqrt{\frac{1}{N_{\text{batch}}}\sum_{\mathrm{a}}\left(g_k(\mathrm{a})-\bar{g}_k^{(T)}(\mathrm{a})\right)^2}$$

where $g_k(\mathrm{a})$ and $\bar{g}_k^{(T)}(\mathrm{a})$ represent the normalized target function and its approximation, respectively, and $N_{\text{batch}}$ is the evaluation batch size of input values. During testing / evaluation, the min-max normalization was performed over $N_{\text{batch}} = 999$ input $\mathrm{a}$ values evenly spaced in the range [-0.5,0.5] for the digitally simulated models, and $N_{\text{batch}} = 25$ input values (every fourth point on an evenly spaced 100 point grid in [-0.5,0.5]) when evaluating the experimental designs on the physical bench. Since RMSE is sensitive to how well normalization maps intensity units to target function units, the Pearson correlation coefficient, defined for the $k$th target function,

$$r_k = \frac{\sum_a\left(g_k(\mathrm{a})-\mu_g\right)\left(\bar{g}_k^{(T)}(\mathrm{a})-\mu_{\bar{g}}\right)}{\sqrt{\sum_a\left(g_k(\mathrm{a})-\mu_g\right)^2\cdot\sum_a\left(\bar{g}_k^{(T)}(\mathrm{a})-\mu_{\bar{g}}\right)^2+\epsilon}},$$

provides a scale-invariant measure of how well the approximation correlates with the ground truth. Here, $\mu_g$ and $\mu_{\bar{g}}$ are the average values of $g_k(\mathrm{a})$ and $\bar{g}_k^{(T)}$, respectively. In the simulated results in **Figures 3-5 and S1**, approximation metrics were evaluated using a global min-max readout whereas in the experiment, to account for pixel response non-uniformity on the detector plane, we applied per-function min-max normalization to both the targets and approximations over a batch of input values.

In the deepfake detection task, a fake video was labeled as positive and a real video as negative. With TP, TN, FP and FN denoting the numbers of true positives, true negatives, false positives and false negatives, respectively, the accuracy, sensitivity and specificity are defined as Accuracy = $\frac{\text{TP + TN}}{\text{TP + TN + FP + FN}}$, Sensitivity = $\frac{\text{TP}}{\text{TP+ FN}}$ and Specificity = $\frac{\text{TN}}{\text{TN+ FP}}$. Sensitivity thus measures how many of the fake videos are flagged as fake, whereas specificity measures how many of the real videos are recognized as real. Two further metrics that do not depend on a decision threshold were derived from the normalized differential score $s_v$ introduced above. To compute the area under the receiver operating characteristic curve (AUROC), the decision threshold applied to $s_v$ was varied, the true positive rate was traced against the false positive rate, and the area under the resulting curve was calculated. To quantify how well the score distributions of the two classes are separated, we also report the Kolmogorov–Smirnov distance, $D_{\text{KS}} = \sup_s |P_{fake}(s) - P_{real}(s)|$, where $P_{fake}$ and $P_{real}$ are the empirical cumulative distribution functions of $s_v$ for the fake and real videos, respectively. Each metric was first evaluated for every one of the $N_v = 15$ video channels individually and then averaged across channels.

## Supplementary Information

The Supplementary Information document includes:

- **Supplementary Figures S1-S5**
- **Target nonlinear function synthesis**
- **Design of the phase-keyed time domain video processor**
- **Experimental design**
- **Training and testing details**

## References

1. Wetzstein, G. *et al.* Inference in artificial intelligence with deep optics and photonics. *Nature* **588**, 39–47 (2020).
2. Shastri, B. J. *et al.* Photonics for artificial intelligence and neuromorphic computing. *Nat. Photonics* **15**, 102–114 (2021).
3. Lin, X. *et al.* All-optical machine learning using diffractive deep neural networks. *Science* **361**, 1004–1008 (2018).
4. Mengu, D. *et al.* At the intersection of optics and deep learning: statistical inference, computing, and inverse design. *Adv. Opt. Photonics* **14**, 209 (2022).
5. Wright, L. G. *et al.* Deep physical neural networks trained with backpropagation. *Nature* **601**, 549–555 (2022).
6. Peng, Y., Choi, S., Padmanaban, N. & Wetzstein, G. Neural holography with camera-in-the-loop training. *ACM Trans. Graph.* **39**, 185 (2020).
7. Feldmann, J. *et al.* Parallel convolutional processing using an integrated photonic tensor core. *Nature* **589**, 52–58 (2021).
8. Dong, B. *et al.* Higher-dimensional processing using a photonic tensor core with continuous-time data. *Nat. Photonics* **17**, 1080–1088 (2023).

9. Che, J. *et al.* High-precision time-domain parallelism photonic computing. *Sci. Adv.* **12**, eaef7533 (2026).
10. DeLange, O. E. Wide-band optical communication systems: Part II—Frequency-division multiplexing. *Proc. IEEE* **58**, 1683–1690 (1970).
11. Tomlinson, W. J. & Lin, C. Optical wavelength-division multiplexer for the 1–1.4 μm spectral region. *Electron. Lett.* **14**, 345–347 (1978).
12. Tucker, R. S., Eisenstein, G. & Korotky, S. K. Optical time-division multiplexing for very high bit-rate transmission. *J. Light. Technol.* **6**, 1737–1749 (1988).
13. Huang, D. *et al.* Optical Coherence Tomography. *Science* **254**, 1178–1181 (1991).
14. Fercher, A. F., Hitzenberger, C. K., Kamp, G. & El-Zaiat, S. Y. Measurement of intraocular distances by backscattering spectral interferometry. *Opt. Commun.* **117**, 43–48 (1995).
15. Leitgeb, R., Hitzenberger, C. & Fercher, A. Performance of fourier domain vs time domain optical coherence tomography. *Opt. Express* **11**, 889 (2003).
16. De Boer, J. F. *et al.* Improved signal-to-noise ratio in spectral-domain compared with time-domain optical coherence tomography. *Opt. Lett.* **28**, 2067 (2003).
17. Luo, Y. *et al.* Design of task-specific optical systems using broadband diffractive neural networks. *Light Sci. Appl.* **8**, 112 (2019).
18. Rahman, M. S. S. & Ozcan, A. Time-Lapse Image Classification Using a Diffractive Neural Network. *Adv. Intell. Syst.* **5**, 2200387 (2023).
19. Shen, C.-Y. *et al.* Wavelength-multiplexed diffractive optical information storage and image projection. *Adv. Photonics* **8**, 046011 (2026).
20. Portes, A., Wang, Y., Shen, C.-Y., Chen, S. & Ozcan, A. Learned optical compression for single-pixel quantitative phase imaging. Preprint at https://doi.org/10.48550/arXiv.2611.01675 (2026).
21. Rahman, M. S. S., Li, Y., Yang, X., Chen, S. & Ozcan, A. Massively parallel and universal approximation of nonlinear functions using diffractive processors. *eLight* **5**, 32 (2025).
22. Rahman, M. S. S., Shen, C.-Y. & Ozcan, A. Universal Function Approximation via Diffractive Optical Processors: Physical Limits, Error Bounds, and Learnability. Preprint at https://doi.org/10.48550/arXiv.2608.04582 (2026).
23. Cheng, Y., Shen, C.-Y., Wang, Y., Chen, S. & Ozcan, A. Wavelength-Multiplexed Nonlinear Computing with a Single-Layer Diffractive Optical Processor. Preprint at https://doi.org/10.48550/arXiv.2609.18155 (2026).

24. Chen, S., Shen, C.-Y., Ghapandar Kashani, P., Cheng, Y. & Ozcan, A. Wavelength Diversity Expands the Expressive Power of Optical Computing. Preprint at https://doi.org/10.48550/arXiv.2610.23070 (2026).
25. Wang, X. & Ozcan, A. Phase Multiplexed Optical Computing: Reconfiguring a Multi-Task Diffractive Optical Processor Using Illumination Phase Diversity. *Laser Photonics Rev.* **20**, e71487 (2026).
26. Chen, S., Li, Y., Wang, Y., Chen, H. & Ozcan, A. Optical generative models. *Nature* **644**, 903–911 (2025).
27. Ghapandar Kashani, P., Chen, S. & Ozcan, A. Scalable, energy-efficient optical-neural architecture for multiplexed deepfake video detection. *eLight* **6**, 27 (2026).
28. Chang, J., Sitzmann, V., Dun, X., Heidrich, W. & Wetzstein, G. Hybrid optical-electronic convolutional neural networks with optimized diffractive optics for image classification. *Sci. Rep.* **8**, 12324 (2018).
29. Işıl, Ç. *et al.* All-optical image denoising using a diffractive visual processor. *Light Sci. Appl.* **13**, 43 (2024).
30. Chen, Y. *et al.* All-analog photoelectronic chip for high-speed vision tasks. *Nature* **623**, 48–57 (2023).
31. Barrington, S., Bohacek, M. & Farid, H. The DeepSpeak Dataset. Preprint at https://doi.org/10.48550/ARXIV.2408.05366 (2024).
32. Goodman, J. W. *Introduction to Fourier Optics*. (W.H. Freeman, New York, 2017).
33. Deng, J. *et al.* RetinaFace: Single-stage Dense Face Localisation in the Wild. Preprint at https://doi.org/10.48550/ARXIV.1905.00641 (2019).
34. Perez, E., Strub, F., De Vries, H., Dumoulin, V. & Courville, A. FiLM: Visual Reasoning with a General Conditioning Layer. *Proc. AAAI Conf. Artif. Intell.* **32**, 3942–3951 (2018).
35. Kingma, D. P. & Ba, J. Adam: A Method for Stochastic Optimization. Preprint at https://doi.org/10.48550/arXiv.1412.6980 (2014).
36. Li, J. *et al.* Massively parallel universal linear transformations using a wavelength-multiplexed diffractive optical network. *Adv. Photonics* **5**, 016003 (2023).
37. Mengu, D., Tabassum, A., Jarrahi, M. & Ozcan, A. Snapshot multispectral imaging using a diffractive optical network. *Light Sci. Appl.* **12**, 86 (2023).
38. Goetz, A. F. H., Vane, G., Solomon, J. E. & Rock, B. N. Imaging Spectrometry for Earth Remote Sensing. *Science* **228**, 1147–1153 (1985).
39. Tearney, G. J., Webb, R. H. & Bouma, B. E. Spectrally encoded confocal microscopy. *Opt. Lett.* **23**, 1152 (1998).
40. Valm, A. M. *et al.* Applying systems-level spectral imaging and analysis to reveal the organelle interactome. *Nature* **546**, 162–167 (2017).

41. Tait, A. N., Nahmias, M. A., Shastri, B. J. & Prucnal, P. R. Broadcast and Weight: An Integrated Network For Scalable Photonic Spike Processing. *J. Light. Technol.* **32**, 4029–4041 (2014).
42. Feng, F., Li, X., Zhang, Z., Gan, J. & Yuan, X. High-speed all-optical neural networks empowered spatiotemporal mode multiplexing. *Light Sci. Appl.* **14**, 342 (2025).
43. Chang, J.-H. R., Kumar, B. V. K. V. & Sankaranarayanan, A. C. Towards multifocal displays with dense focal stacks. *ACM Trans. Graph.* **37**, 198 (2018).
44. Love, G. D. *et al.* High-speed switchable lens enables the development of a volumetric stereoscopic display. *Opt. Express* **17**, 15716 (2009).
45. Zheng, G., Kolner, C. & Yang, C. Microscopy refocusing and dark-field imaging by using a simple LED array. *Opt. Lett.* **36**, 3987 (2011).
46. Guo, K. *et al.* Microscopy illumination engineering using a low-cost liquid crystal display. *Biomed. Opt. Express* **6**, 574 (2015).
47. Weber, H. G. *et al.* Single channel 1.28 Tbit/s and 2.56 Tbit/s DQPSK transmission. *Electron. Lett.* **42**, 178–179 (2006).
48. Wojtkowski, M., Leitgeb, R., Kowalczyk, A., Bajraszewski, T. & Fercher, A. F. In vivo human retinal imaging by Fourier domain optical coherence tomography. *J. Biomed. Opt.* **7**, 457–463 (2002).
49. Choma, M., Sarunic, M., Yang, C. & Izatt, J. Sensitivity advantage of swept source and Fourier domain optical coherence tomography. *Opt. Express* **11**, 2183 (2003).
50. Yun, S., Tearney, G., Bouma, B., Park, B. & De Boer, J. High-speed spectral-domain optical coherence tomography at 1.3 μm wavelength. *Opt. Express* **11**, 3598 (2003).
51. Nassif, N. *et al.* In vivo human retinal imaging by ultrahigh-speed spectral domain optical coherence tomography. *Opt. Lett.* **29**, 480 (2004).
52. De Boer, J. F., Leitgeb, R. & Wojtkowski, M. Twenty-five years of optical coherence tomography: the paradigm shift in sensitivity and speed provided by Fourier domain OCT [Invited]. *Biomed. Opt. Express* **8**, 3248 (2017).
53. Waller, L., Kou, S. S., Sheppard, C. J. R. & Barbastathis, G. Phase from chromatic aberrations. *Opt. Express* **18**, 22817 (2010).
54. Phillips, Z. F., Chen, M. & Waller, L. Single-shot quantitative phase microscopy with color-multiplexed differential phase contrast (cDPC). *PLOS ONE* **12**, e0171228 (2017).

55. Chinn, S. R., Swanson, E. A. & Fujimoto, J. G. Optical coherence tomography using a frequency-tunable optical source. *Opt. Lett.* **22**, 340 (1997).
56. Yun, S., Tearney, G., De Boer, J., Iftimia, N. & Bouma, B. High-speed optical frequency-domain imaging. *Opt. Express* **11**, 2953 (2003).
57. Huber, R., Wojtkowski, M. & Fujimoto, J. G. Fourier Domain Mode Locking (FDML): A new laser operating regime and applications for optical coherence tomography. *Opt. Express* **14**, 3225 (2006).
58. Swanson, E. A. *et al.* In vivo retinal imaging by optical coherence tomography. *Opt. Lett.* **18**, 1864 (1993).
59. Tearney, G. J. *et al.* Rapid acquisition of in vivo biological images by use of optical coherence tomography. *Opt. Lett.* **21**, 1408 (1996).
60. Tearney, G. J. *et al.* In Vivo Endoscopic Optical Biopsy with Optical Coherence Tomography. *Science* **276**, 2037–2039 (1997).
61. Drexler, W. *et al.* Ultrahigh-resolution ophthalmic optical coherence tomography. *Nat. Med.* **7**, 502–507 (2001).
62. Sackesyn, S., Ma, C., Dambre, J. & Bienstman, P. Experimental realization of integrated photonic reservoir computing for nonlinear fiber distortion compensation. *Opt. Express* **29**, 30991 (2021).
63. Donati, G., Mirasso, C. R., Mancinelli, M., Pavesi, L. & Argyris, A. Microring resonators with external optical feedback for time delay reservoir computing. *Opt. Express* **30**, 522 (2022).
64. Vandoorne, K. *et al.* Experimental demonstration of reservoir computing on a silicon photonics chip. *Nat. Commun.* **5**, 3541 (2014).
65. Gustafsson, M. G. L. Surpassing the lateral resolution limit by a factor of two using structured illumination microscopy. *J. Microsc.* **198**, 82–87 (2000).
66. Bishara, W., Su, T.-W., Coskun, A. F. & Ozcan, A. Lensfree on-chip microscopy over a wide field-of-view using pixel super-resolution. *Opt. Express* **18**, 11181 (2010).
67. Zheng, G., Horstmeyer, R. & Yang, C. Wide-field, high-resolution Fourier ptychographic microscopy. *Nat. Photonics* **7**, 739–745 (2013).

# Figures

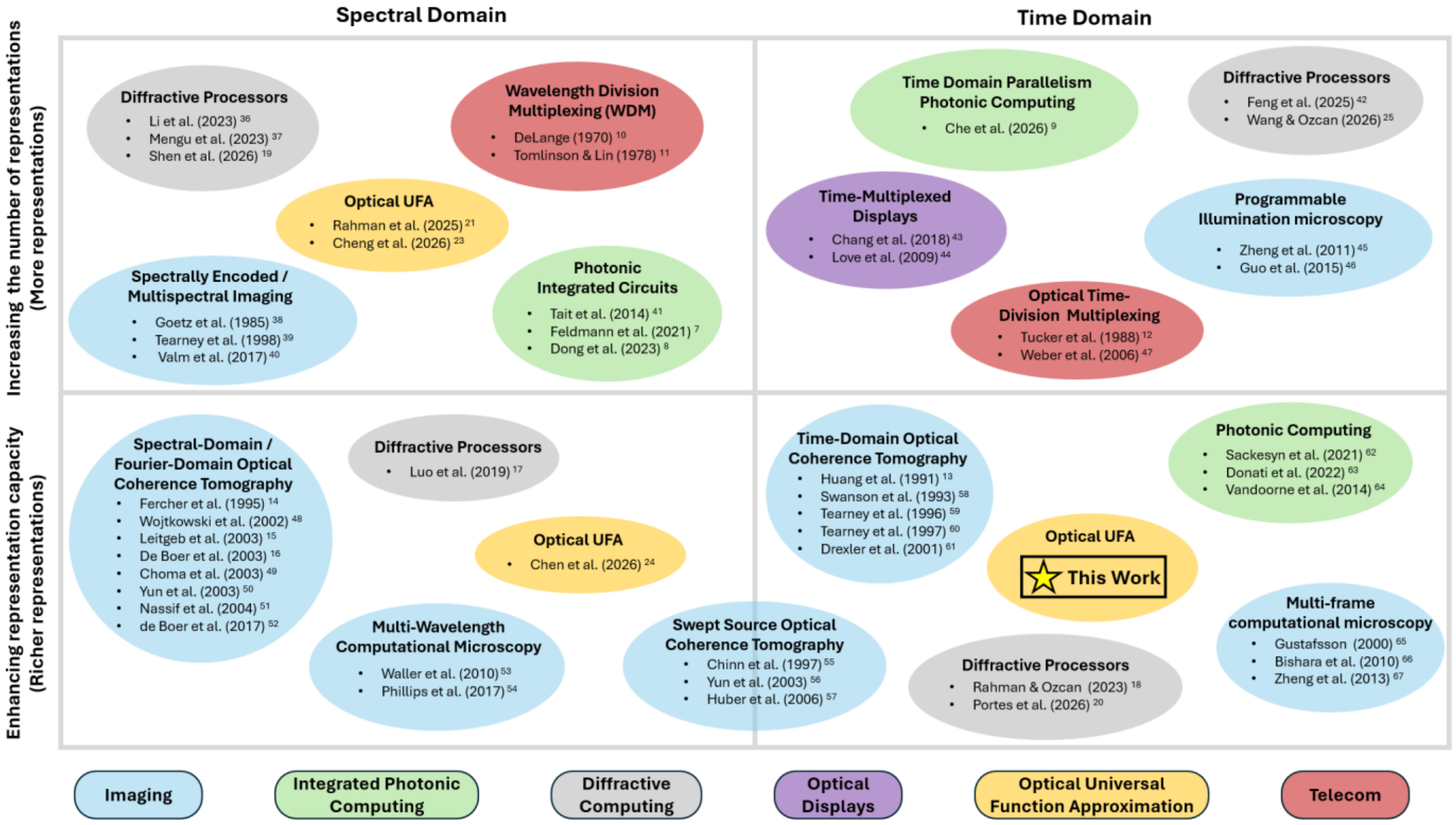

**Figure 1. Optical methods with spectral domain and time domain information processing**. Various optical methods aim to increase the capabilities of an optical system through additional degrees of freedom afforded by temporal processing. Additional degrees of freedom can similarly be derived from the spectral domain, and either temporal or spectral degrees of freedom can be used to increase the number of representations an optical system can form (i.e., to have more representations) or to enhance representation capacity of system outputs (i.e., to have richer representations). The four combinations of these methods and uses/benefits of these degrees of freedom in optical systems are shown with sample applications and prior works for each: (Top Left) spectral domain processing for increasing number of representations [36,37,19,10,11,21,23,38–41,7,8], (Top Right) time domain processing for increasing number of representations [9,42,25,43–46,12,47], (Bottom Left) spectral domain processing for increased representation capacity [14,48,15,16,49–52,17,24,53,54], and (Bottom Right) temporal domain processing for increased representation capacity [55–57,13,58–64,18,20,65–67].

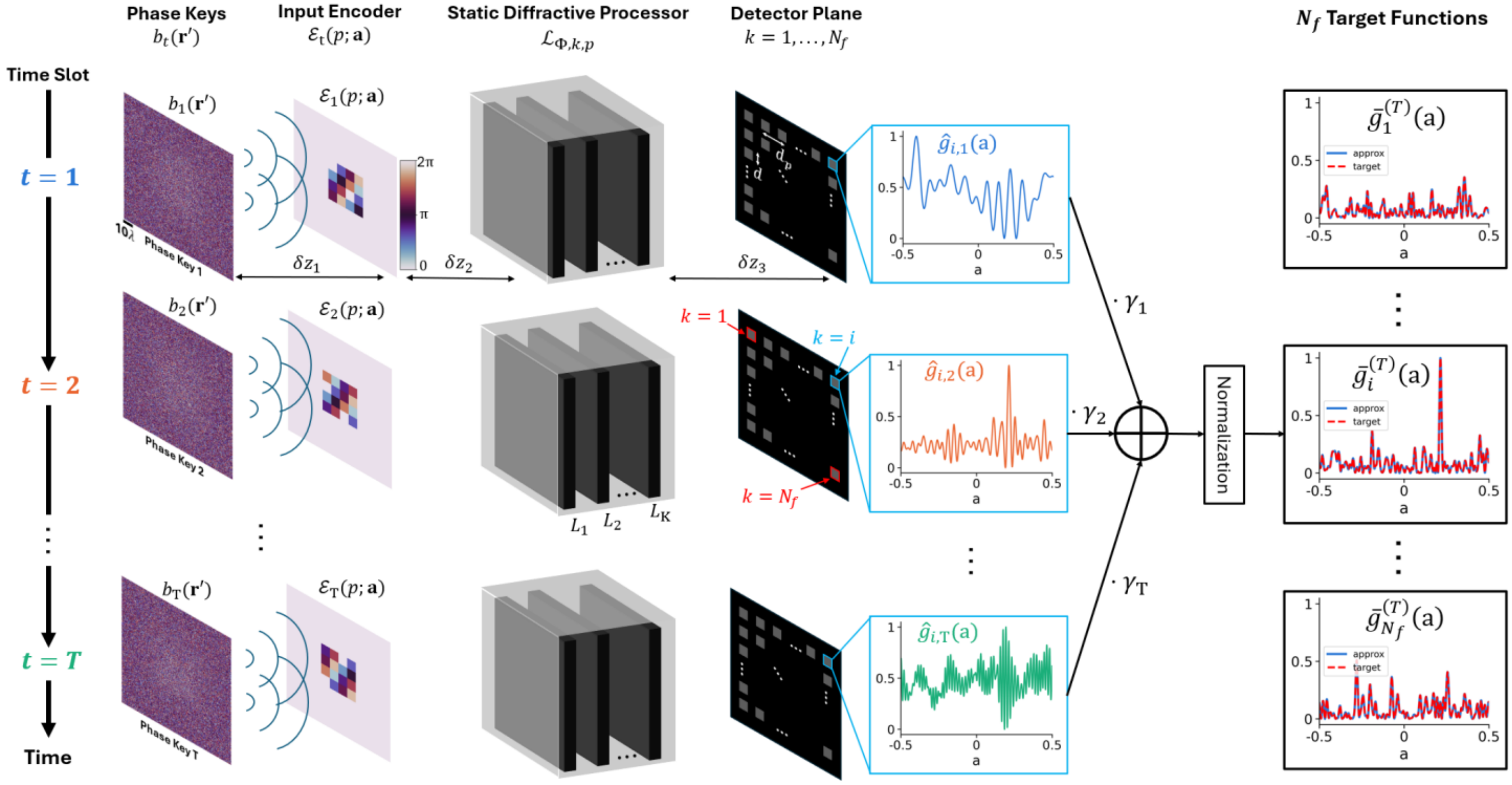

**Figure 2. System diagram of the time-domain phase-keyed optical processor.** During each time slot, $t$, a coherent plane wave illuminates a learned phase key, $b_1(r')$, $b_2(r')\ldots, b_T(r')$, sequentially in time. Each input value, **a**, is phase encoded onto the input plane through a time-dependent optical encoder, $\mathcal{E}_t(\mathrm{p};\mathbf{a})$. Each phase key conditions a static K-layer diffractive processor, $\mathcal{L}_{\Phi,k,p}$, to execute a distinct set of spatially varying PSFs at detector region $k$ for each harmonic encoded at position $p$ on the input plane. The detector plane contains $N_f$ detector regions (each corresponding to a distinct target nonlinear function) that simultaneously read out raw intensity values each time frame. The raw nonlinear function approximation, $\hat{g}_k^{(T)}(a)$, is formed by integrating across all time frames, each with a relative integration time $\gamma_t$, and is subsequently normalized to convert raw optical intensity units to the target function range, i.e., $\bar{g}_k^{(T)}(\mathrm{a}) = \mathcal{N}(\hat{g}_k^{(T)}(\mathrm{a}))$. The bandwidth enhancement achieved in this work concerns the Fourier representation of nonlinear functions over their computational input variables, and is distinct from the spatial-frequency spectrum of propagating optical wavefields manipulated in conventional Fourier optics.

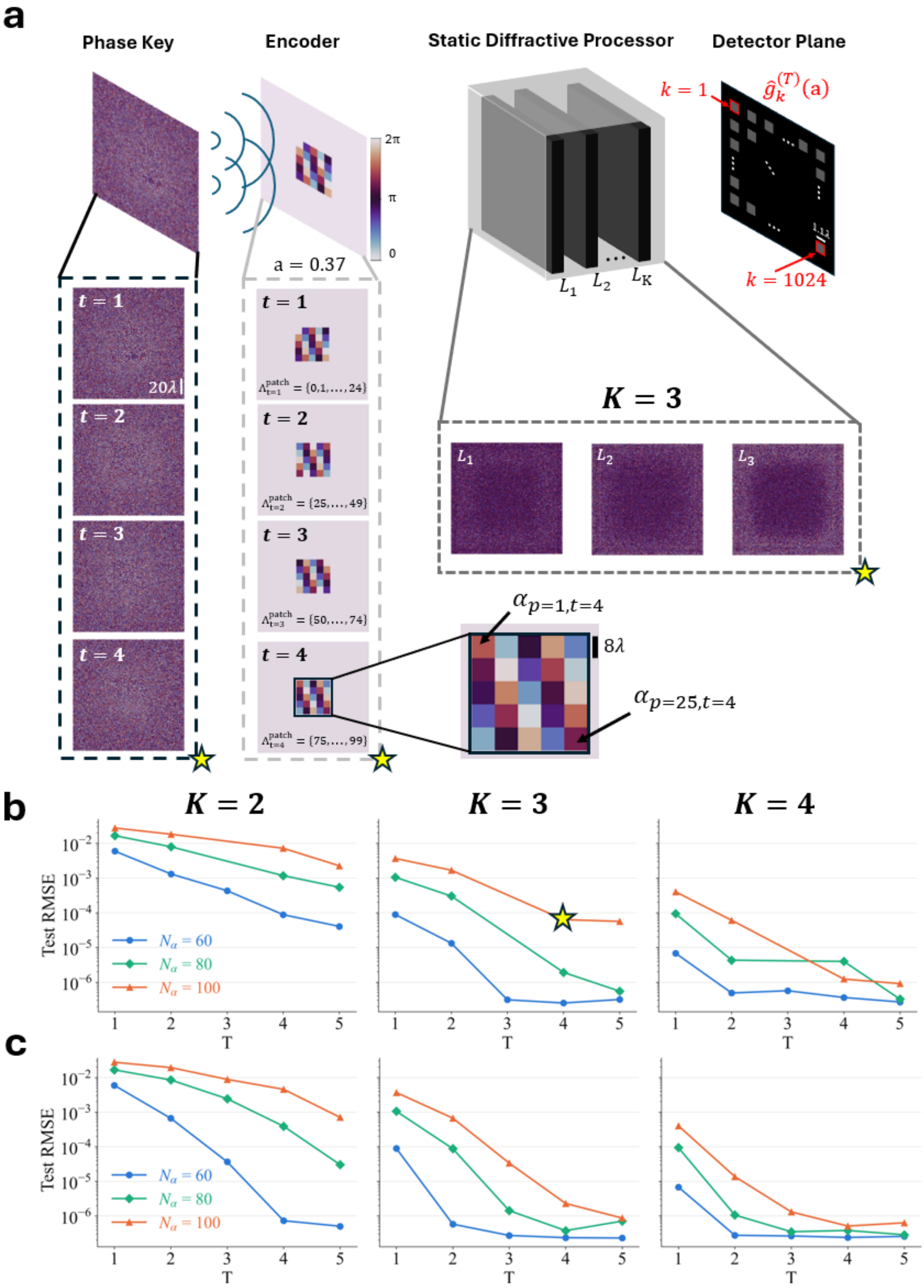

**Figure 3. Phase-keyed diffractive processor sample design and numerical results.** **(a)** Sample phase key, input encoding, and diffractive processor for a design with $T = 4, \mathrm{K} = 3, \mathrm{N}_\alpha = 100, \mathrm{N_f} = 1024$ and a harmonic time multiplexing strategy. For time slot $t$, the harmonics in the patch block, ${\Lambda_t}^{\text{patch}} = \{\alpha_{1,t}, \alpha_{2,t}, \ldots, \alpha_{N_p,t}\}$, along with the DC component, $\{0\}$, are phase encoded onto the encoding plane through $\mathcal{E}_t(p; a) = 2\pi\alpha_{p,t}\mathrm{a}$. Here, $N_p$ represents the number of harmonic-encoding patches at each time slot; the transparent background additionally supplies DC. The harmonics are each assigned a square region on the encoding plane which holds the phase value given by $\mathcal{E}_t(p; \mathrm{a})$. These regions are rasterized across the encoding plane with the $p = 1$ region at the top left and $p = N_p$ at the bottom right. **(b)**

Average test RMSE across $N_f = 1024$ distinct target functions for a time multiplexed harmonic encoding where $N_p = N_\alpha/T$ and a diffractive processor feature budget of $N = 2N_\alpha N_f$. The target nonlinear functions are randomly synthesized from $N_\alpha = 60$ (blue curves), $N_\alpha = 80$ (green curves), $N_\alpha = 100$ (orange curves) harmonics. Only designs where $T$ divides $N_\alpha$ evenly are plotted. The side length of the square encoding region for each harmonic grows inversely proportional to $\sqrt{N_p}$ in order to maintain the same total encoding patch footprint for different values of $T$. The yellow star corresponds to the design where the phase distributions on keys, input plane, and diffractive layers in subfigure **(a)** are derived from. **(c)** Average test RMSE across $N_f = 1024$ distinct target functions with a feature budget $N = 2N_\alpha N_f$ for a static harmonic encoding strategy where $N_p = N_\alpha$. Columns across subfigures **(b), (c)** show approximation RMSE for the same target functions for diffractive processor designs with $K = 2, 3, 4$ diffractive layers while maintaining the same feature budget $N = 2N_\alpha N_f$.

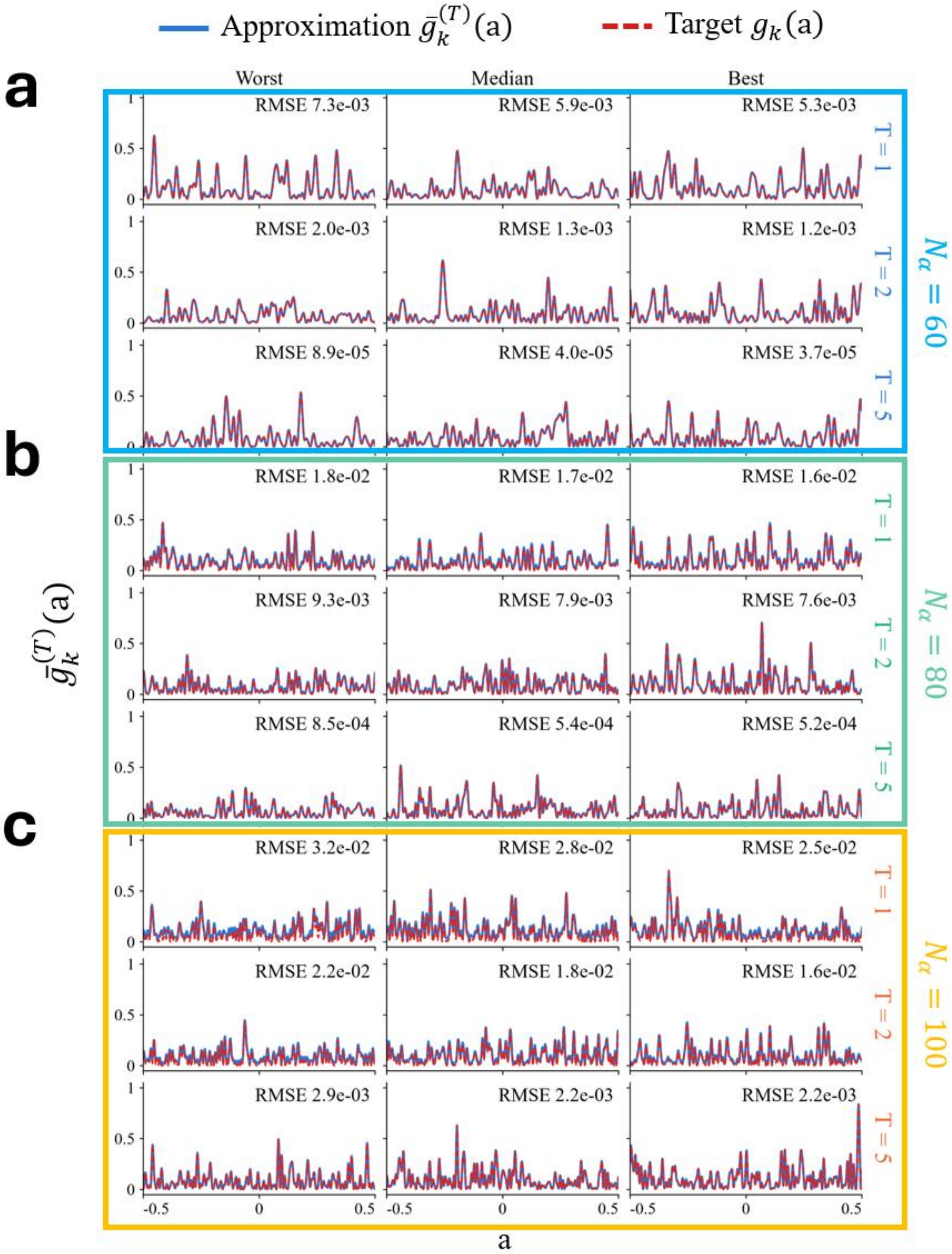

**Figure 4. The worst, median, and best normalized function approximations, $\bar{g}_k^{(T)} = \mathcal{N}(\hat{g}_k^{(T)})$, for designs with K = 2 diffractive layers, $T = 1, 2, 5$ time slots, and harmonic time multiplexing encoding.** The target nonlinear functions are synthesized with **(a)** $N_\alpha = 60$ (blue outline), **(b)** $N_\alpha = 80$ (green outline), **(c)** $N_\alpha = 100$ (orange outline) harmonics. Each time slot, a distinct set of $N_p = N_\alpha/T$ harmonics are encoded on the input encoding plane.

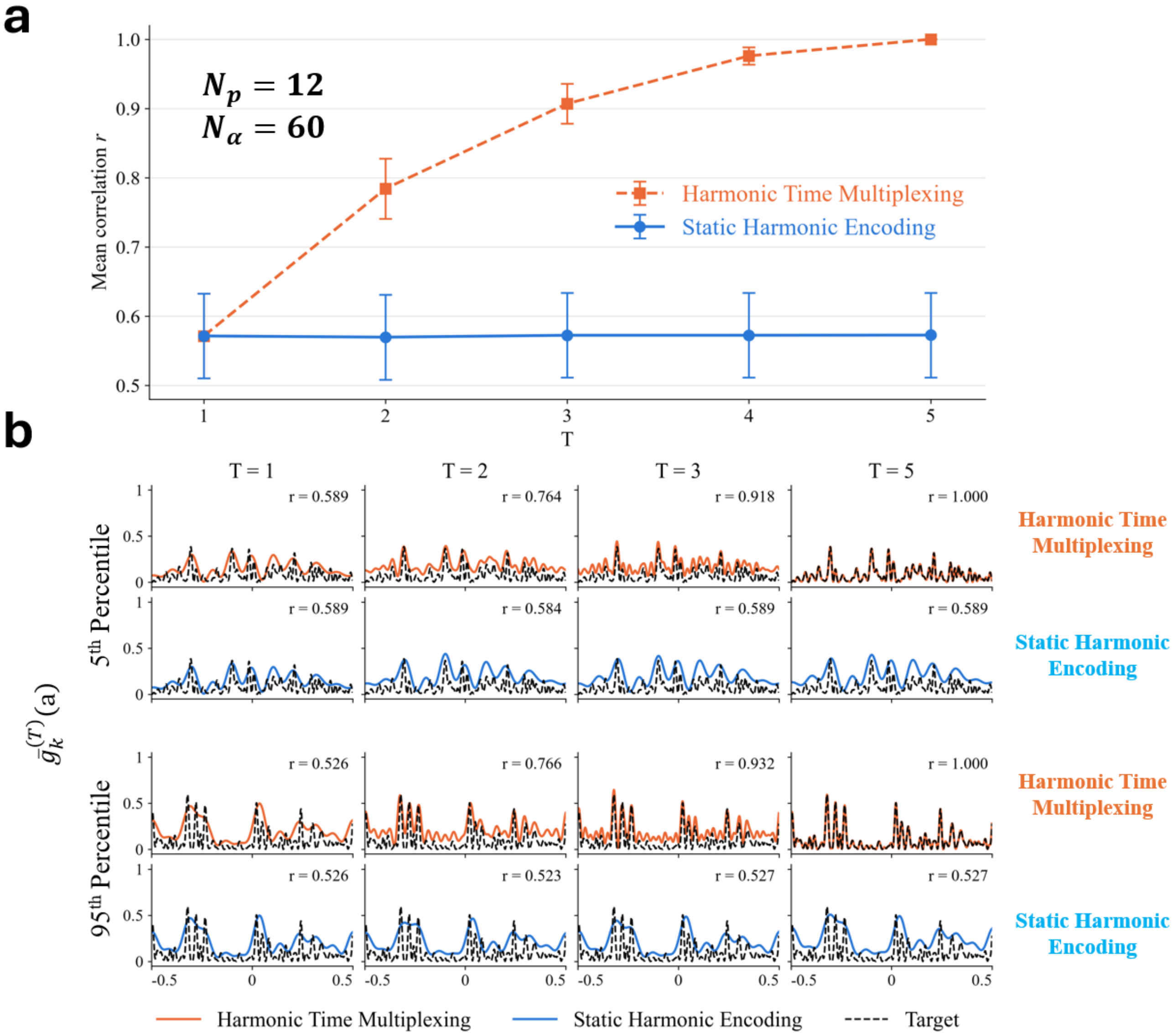

**Figure 5. Comparison of harmonic time multiplexing and static harmonic encoding-based function approximation with a fixed $N_p = 12$ harmonics encoded per slot and target nonlinear functions synthesized from $N_\alpha = 60$ harmonics.** **(a)** Average correlation of function approximations with $N_f = 1024$ distinct target nonlinear functions for harmonic time multiplexing (orange) and static harmonic encoding (blue). For static encoding, the same harmonic set $\Lambda_{static} = \{0,1,\ldots,11\}$ is encoded each time slot. For harmonic time multiplexing, the harmonic set encoded at slot $t$ is $\Lambda_t = \{12(t-1),\ldots,12t-1\} \cup \{0\}$ for $t = 1,\ldots,T$. Error bars show +/- 1 standard deviation of the correlation across the $N_f$ functions. **(b)** Sample normalized function approximations for harmonic time multiplexing (orange) and static harmonic encoding (blue) as more time slots are introduced. The top and bottom two rows correspond to the function approximations in the $5^{th}$ and $95^{th}$ percentile of approximation RMSE for the shared $T = 1$ design. Each row shows the approximation of that same target function as $T$ increases. The designs involve a $K = 3$ −layer diffractive network with $N = 2N_\alpha N_f$ diffractive features distributed among the layers.

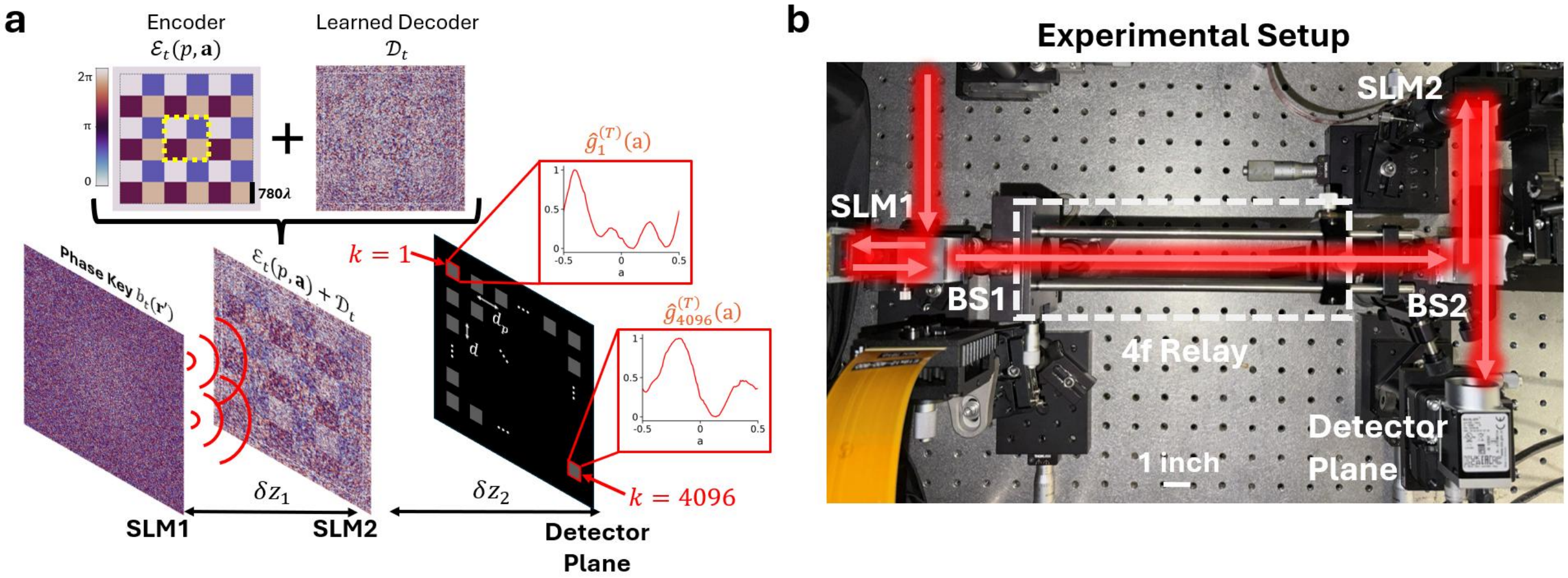

**Figure 6. The experimental system for parallel approximation of $N_f = 4096$ distinct target nonlinear functions synthesized with $N_\alpha = 4$ harmonics. (a)** The experimental design of the time domain processor follows an encoder – decoder architecture, where a learned decoder phase pattern, $\mathcal{D}_t$, is superimposed onto the encoder plane. The effective axial separations between the phase key plane and the encoder-decoder plane and between the encoder-decoder plane and the detector plane were chosen to be $\delta z_1 \approx 35\mathrm{mm}$ and $\delta z_2 \approx 176\mathrm{mm}$, respectively. At each time frame, a static harmonic set $\Lambda = \{0,1,2,3\}$ is encoded onto the input plane in a 2x2 patch (outlined in yellow). The 2x2 patch was tiled in a 3x3 grid to extend the spatial reach of the encoded harmonics. The detector regions on the detector plane consist of 4x4 CMOS pixels binned together and have a detector-to-detector pitch of 8 pixels. **(b)** A picture of the experimental setup. A coherent plane wave with a wavelength of $\lambda = 635\mathrm{nm}$ illuminates the phase keys displayed on a phase-only SLM, SLM1, after being redirected by a beamsplitter BS1. A 4f optical relay is used in between the phase key and a second beamsplitter, BS2, which redirects the light to the encoder/decoder displayed on another phase-only SLM, SLM2. The field then propagates to a CMOS image sensor which captures the intensity of the optical field and reads out the raw, unnormalized function values. For each time slot, the output values of all $N_f = 4096$ function approximations $\hat{g}_{k,t}(\mathrm{a})$ are read in parallel in a single optical forward pass through this system.

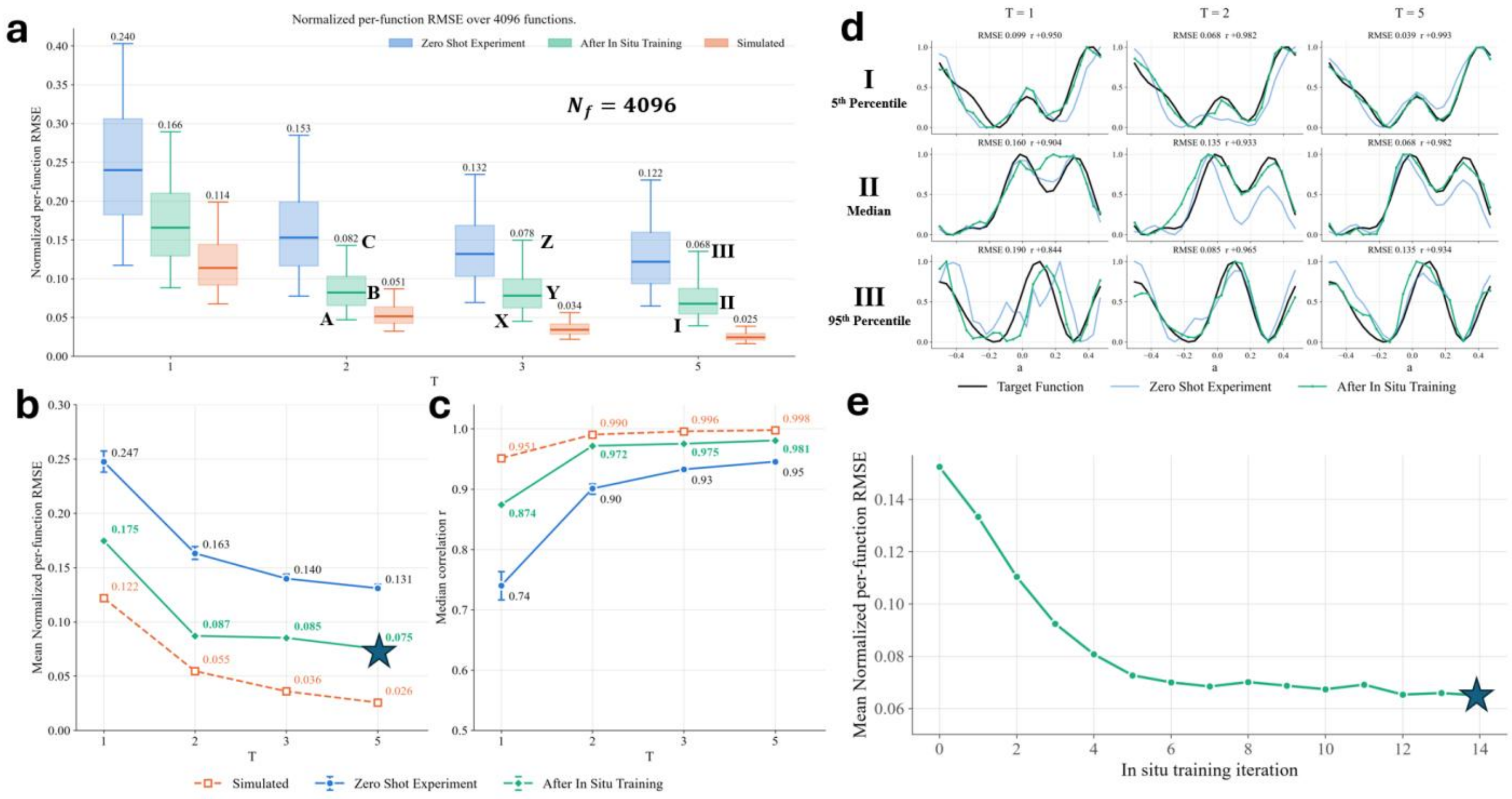

**Figure 7. Experimental results for the zero shot experiment (blue), after in-situ training (green), and the digitally simulated model (orange).** The metrics are computed after normalizing both the target function and raw intensity detector measurements to a [0,1] range. **(a)** Median RMSE across $N_f = 4096$ distinct nonlinear functions after averaging over three passes (listed above each box). Box boundaries correspond to $75^{th}$ and $25^{th}$ percentiles and top and bottom whiskers of the box plot measure the $95^{th}$ and $5^{th}$ percentile RMSE across all functions, respectively. **(b)** Average RMSE across all functions with the error bars denoting the max and min over three successive passes. **(c)** Median Pearson correlation coefficient of target functions with approximations with error bars denoting max and min over three successive passes. **(d)** Sample target functions (black curve) and normalized function approximations before (blue curve) and after in situ training (green curve) for designs with $T = 1, 2, 5$ total time slots. The function approximation RMSE and correlation metrics above each plot compare the ground truth target functions with post-in-situ training approximations (green curves). The functions marked I, II, and III represent the $5^{th}$ percentile, median, and $95^{th}$ percentile RMSE functions for the $T = 5$ model after in situ training. Additional sample functions corresponding to $T = 2$ and $T = 3$ models’ $5^{th}$ percentiles, medians, and $95^{th}$ percentiles are available in **Supplementary Figures S2, S3**. **(e)** Average function approximation RMSE during the in-situ training for the $T = 5$ design. The models were optimized in situ using the camera-in-the-loop (CITL) algorithm (see **Methods**) and the best performing model, marked with a star, was selected. The starred data points in subfigures **(b)** and **(e)** correspond to the same model evaluated at different points in time; the reported RMSE therefore differs slightly due to drifts in the optical setup, noise, source fluctuations, etc.

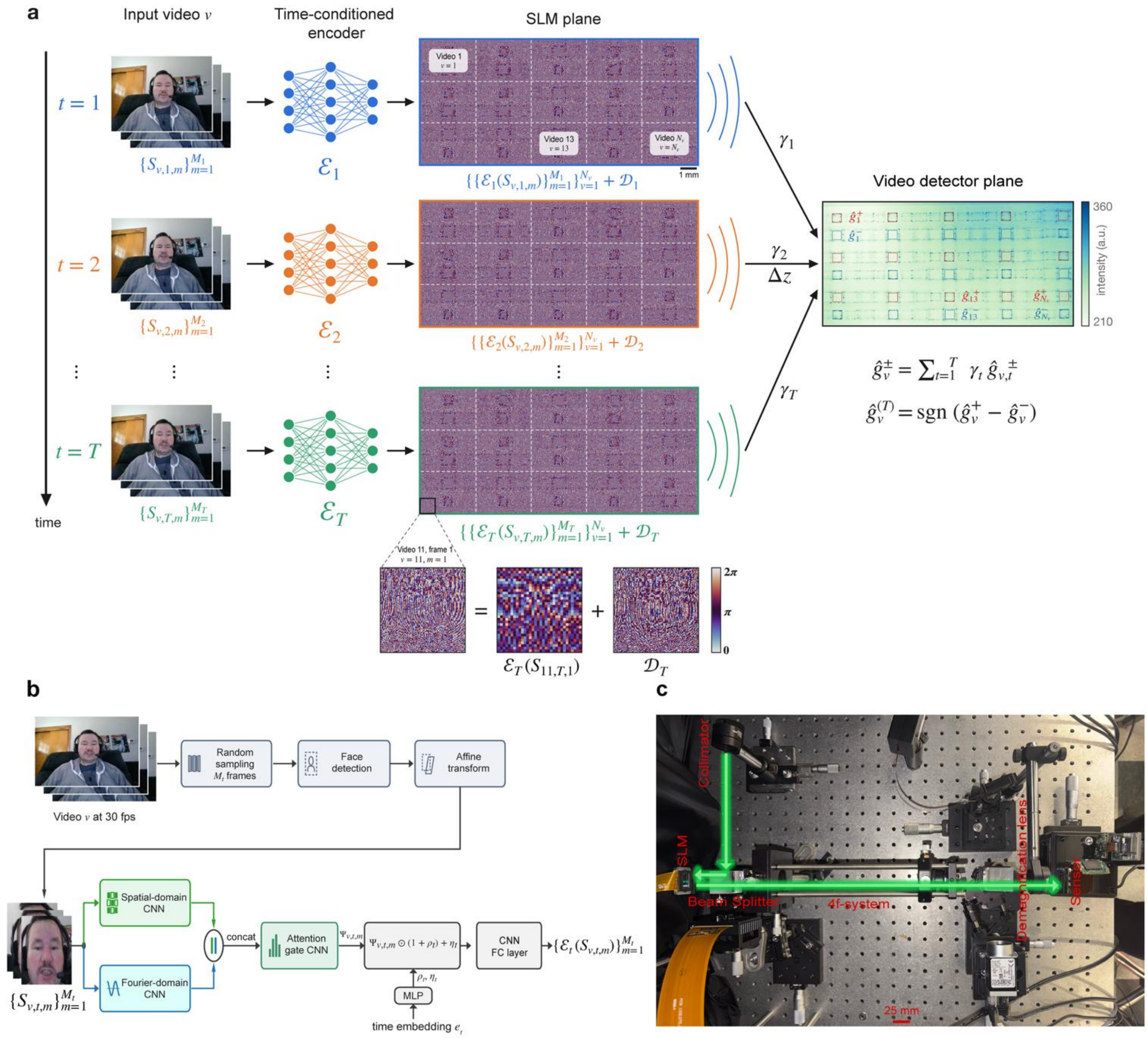

**Figure 8. Multiplexed video processing using a phase-keyed time-domain diffractive optical processor. (a)** Phase-keyed time-domain diffractive video classifier. In each time slot $t$, frames $\{S_{v,t,m}\}_{m=1}^{M_t}$ are randomly sampled from each input video $v$ and encoded into phase patterns by the time-conditioned encoder. The encoded frames of all $N_v$ videos are tiled across the encoder (SLM) plane, with one video channel per region (dashed lines), and the learned, time slot-dependent decoder phase bias $\mathcal{D}_t$ is superimposed onto them. The zoomed-in region shows the phase displayed for one frame ($v = 11$, $m = 1$), which is the sum of the encoder phase $\mathcal{E}_T$ $(S_{11,T,1})$ and the decoder phase $\mathcal{D}_T$. Under coherent illumination, the field propagates over a distance $\Delta z = \delta z_2$ to the video detector plane, where each video channel is read out by a differential detector pair with intensities $\hat{g}_{v,t}{}^{+}$ (red for fake video) and $\hat{g}_{v,t}{}^{-}$ (blue for real video). These intensities are integrated over the $T$ time slots with optimized weights $\gamma_t$, $\hat{g}_v^{\pm} = \sum_{t=1}^{T} \gamma_t \hat{g}_{v,t}^{\pm}$, and the sign of $\hat{g}_v^{+} - \hat{g}_v^{-}$ classifies the video as fake if it is non-negative or real if it is negative. **(b)** Digital feature extraction by the time-conditioned encoder. From video $v$, $M_t$ frames are sampled at random at time slot $t$, and face detection and an affine transform yield the standardized face frames $S_{v,t,m}$. Each frame is processed in parallel by a spatial-domain and a Fourier-domain convolutional neural network (CNN); their concatenated outputs pass through an attention-gate CNN to give the features $\Psi_{v,t,m}$. A multilayer perceptron (MLP) maps the time embedding $e_t$ to a scale $\rho_t$ and a shift $\eta_t$, which modulate the features as $\Psi_{v,t,m} \odot (1 + \rho_t) + \eta_t$. A CNN with a fully connected (FC) layer then produces the encoded phase patterns $\mathcal{E}_t$ $(S_{v,t,m})$. **(c)** Photograph of the experimental setup. A beam splitter directs the collimated light

onto the SLM, and the reflected field passes through a 4f system and a demagnification lens to the image sensor. Green arrows trace the optical path.

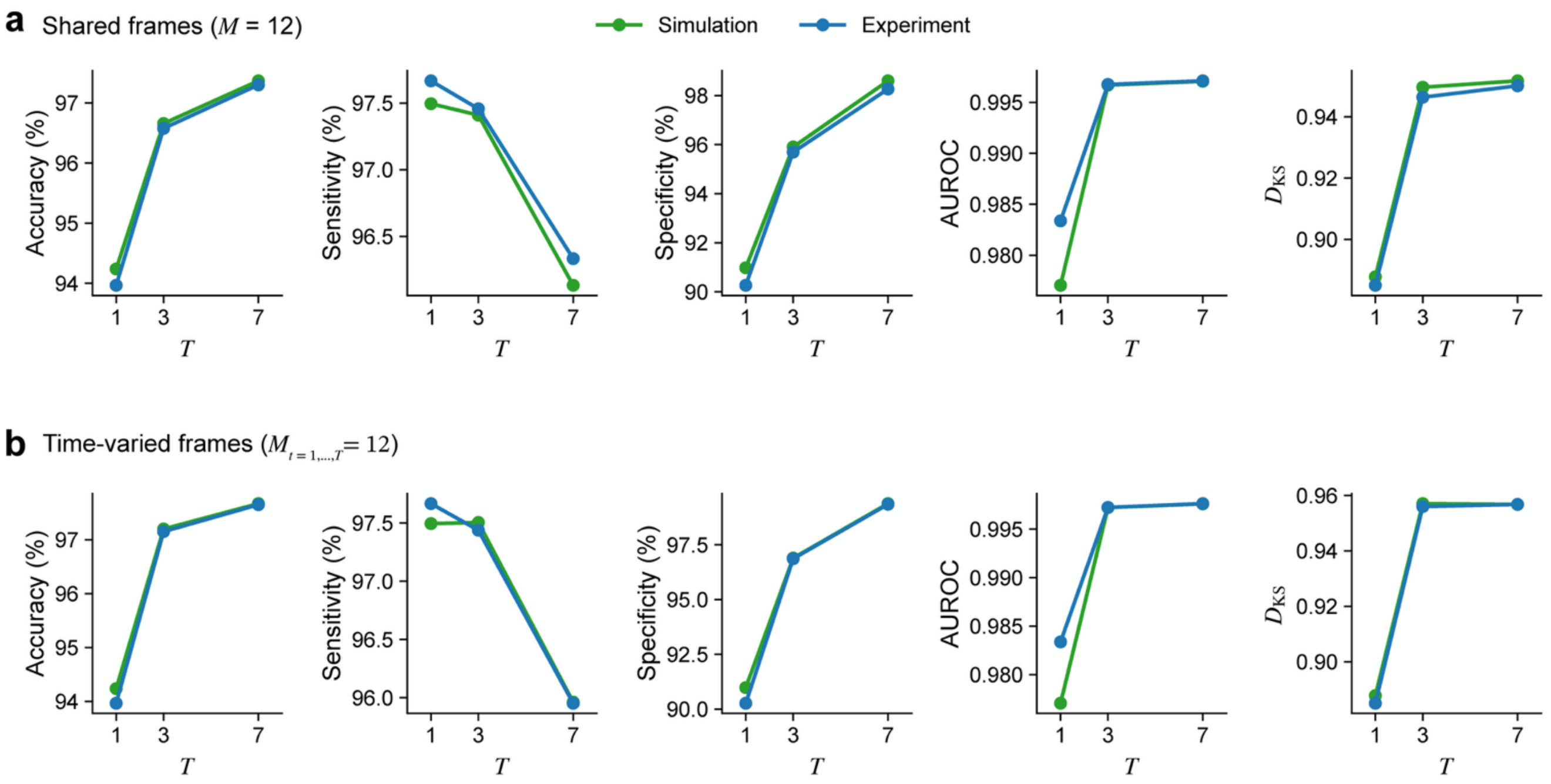

**Figure 9. Simulated and experimental deepfake video detection performance of the phase-keyed time-domain diffractive processor as a function of $T = 1$, 3 and 7. (a,b)** Classification accuracy, sensitivity (fraction of fake videos correctly detected), specificity (fraction of real videos correctly identified), area under the receiver operating characteristic curve (AUROC) and Kolmogorov–Smirnov distance between the output score distributions of real and fake videos ($D_{KS}$) as a function of the number of time slots, $T = 1$, 3 and 7, in the shared-frame mode **(a)**, in which the same $M = 12$ frames are encoded in every time slot, and the time-varied mode **(b)**, in which a different set of $M_t = 12$ frames is encoded in each time slot $t$. Green, in silico simulation; blue, experiment (*zero shot*, without in situ training). For each $T > 1$, the same trained model was evaluated in both modes; the $T = 1$ data are therefore identical in **(a)** and **(b)**. Metrics were calculated separately for each of the $N_v = 15$ parallel video channels and then averaged. Each data point is based on 1,400 multiplexed readouts (21,000 video classifications; 10,500 real and 10,500 fake). In both modes of operation shown in **(a,b)**, accuracy, specificity, AUROC and the Kolmogorov–Smirnov distance increase with $T$, whereas sensitivity decreases slightly, and the experimental results closely follow the simulations.

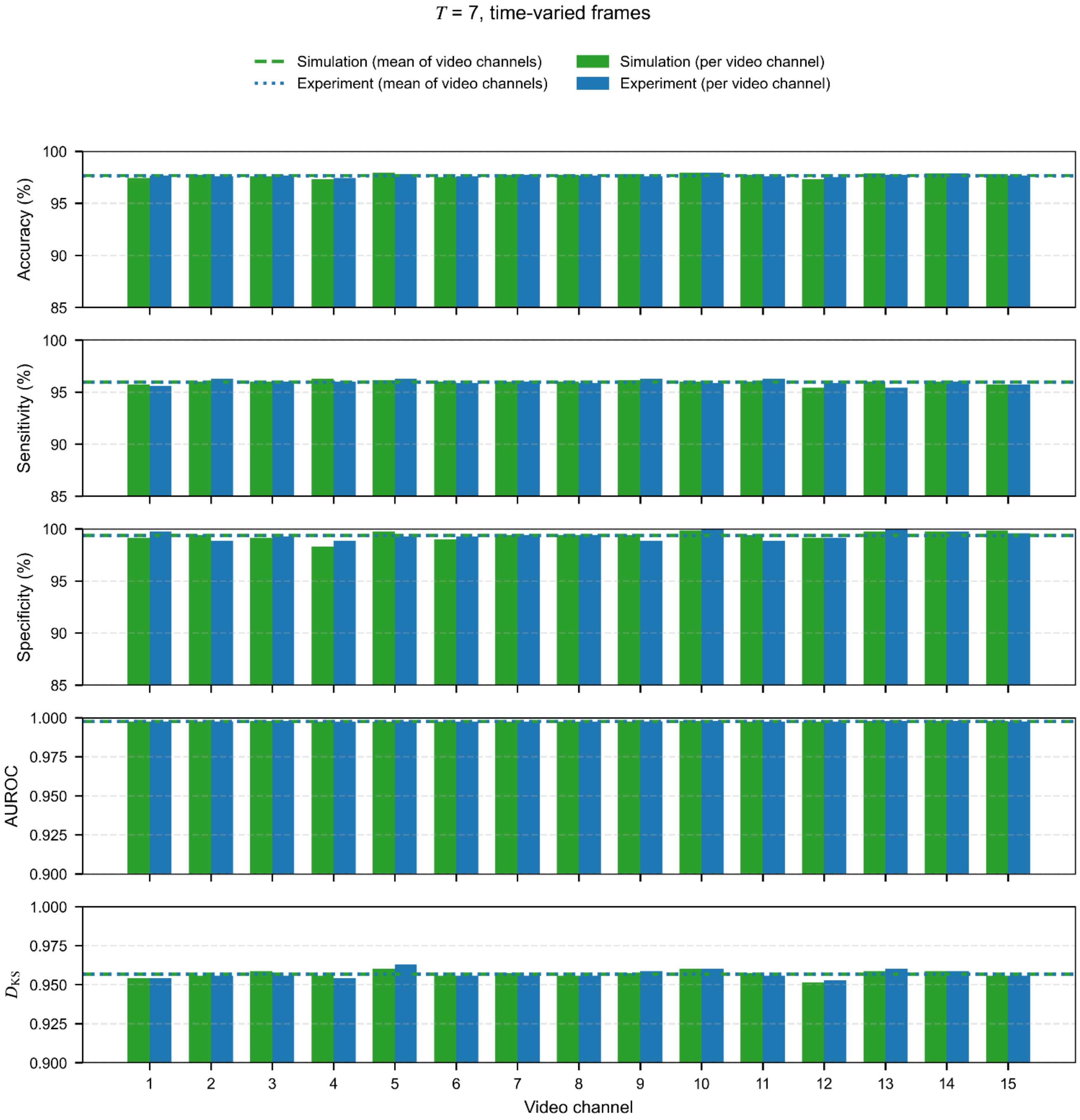

**Figure 10. Channel-wise deepfake video detection performance of the $T = 7$ phase-keyed time-domain diffractive processor.** Accuracy, sensitivity, specificity, AUROC, and $D_{KS}$ of each of the $N_v = 15$ parallel video channels for the $T = 7$ processor operated in the time-varied mode, in which a different set of $M_t = 12$ frames is encoded in each time slot $t$. Green bars, in silico simulation; blue bars, experiment (zero shot, without in situ training). The dashed green and dotted blue lines mark the mean over all video channels in simulation and experiment, respectively, which correspond to the $T = 7$ data points in **Figure 9b** (mean accuracies of 97.67% and 97.65%, sensitivities of 95.96% and 95.95%, and specificities of 99.38% and 99.35% in simulation and experiment, respectively; an AUROC of 0.9976 in both; and a $D_{KS}$ of 0.957 in both simulation and experiment). Across all channels, the accuracy has a standard deviation of only 0.21 and 0.13 percentage points in simulation and experiment, respectively, ranging from 97.29% (channels 4 and 12) to 97.93% (channels 5 and 10) in simulation and from 97.43% (channel 4) to 97.93% (channel 10) in experiment. Every channel performs close to the mean in every metric, showing that the spatially multiplexed video channels act as

essentially identical classifiers. Each bar is based on 1,400 multiplexed readouts per channel from the balanced blind test set (also see **Figure S4** for the $T = 3$ processor).